\documentclass[twocolumn,trackchanges]{aastex701}

\usepackage{graphicx}	
\usepackage{amsmath}	
\usepackage{appendix}
\usepackage{makecell}
\usepackage{array}
\usepackage{booktabs}
\usepackage{multirow}
\usepackage[normalem]{ulem}

\begin{document}

\title{Internal Dynamics and Galactic Environment of the Intermediate-age Open Clusters NGC 2192 and Trumpler 12}

\correspondingauthor{D. Bisht}
\email{devendrabisht297@gmail.com}  

\author[orcid=0000-0002-8988-8434, sname=Bisht, gname=D.]{D. Bisht}
\thanks{devendrabisht297@gmail.com}
\affiliation{Indian Centre For Space Physics,
466, Barakhola, Singabari Road, Netai Nagar, Kolkata, West Bengal, 700099, India}
\affiliation{School of Allied Sciences, Graphic Era Hill University,
Bhimtal Campus, Bhimtal 263136, Uttarakhand, India}
\affiliation{Centre for Promotion of Research, Graphic Era (Deemed to be) University Dehradun, Uttarakhand–248002, India}
\email{devendrabisht297@gmail.com}

\author[orcid=0000-0001-7359-3300, sname=Jiang, gname=D.]{Ing-Guey Jiang}\thanks{E-mail: jiang@phys.nthu.edu.tw}
\affiliation{Department of Physics and Institute of Astronomy, National Tsing-Hua University, Hsinchu 30013, Taiwan}
\email{jiang@phys.nthu.edu.tw}

\author[orcid=0000-0001-7940-3731, sname=Çınar, gname=Deniz Cennet]{Deniz Cennet Çınar}\thanks{E-mail: denizcennetcinar@gmail.com}
\affiliation{Programme of Astronomy and Space Sciences, Institute of Graduate Studies in Science, Istanbul University, Istanbul, 34116, Turkey}
\email{denizcdursun@gmail.com}

\author[orcid=0000-0003-1339-9148, sname=Taşdemir, gname=Seval]{Seval Taşdemir}\thanks{E-mail: tasdemirr.seval@gmail.com}
\affiliation{Programme of Astronomy and Space Sciences, Institute of Graduate Studies in Science, Istanbul University, Istanbul, 34116, Turkey}
\email{tasdemirr.seval@gmail.com}

\author[sname=Belwal, gname=K.]{K. Belwal}
\affiliation{Indian Centre For Space Physics,
466, Barakhola, Singabari Road, Netai Nagar, Kolkata, West Bengal, 700099, India}
\email{kuldeepbelwal1997@gmail.com} 

\author[0000-0003-3510-1509]{Sel\c{c}uk Bilir} 
\affiliation{Istanbul University, Faculty of Science, Department of Astronomy and Space Sciences, 34119, Beyaz\i t, Istanbul, Turkey} 
\email{sbilir@istanbul.edu.tr}

\author[sname=Durgapal, gname=Alok]{Alok Durgapal}
\affiliation{Center of Advanced Study, Department of Physics, D. S. B. Campus, Kumaun University, Nainital 263002, India}
\email{alokdurgapal@gmail.como}

\author[sname=Raj, gname=A.]{A. Raj}
\affiliation{Indian Centre For Space Physics,
466, Barakhola, Singabari Road, Netai Nagar, Kolkata, West Bengal, 700099, India}
\email{raj@example.com}

\author[sname= Singh Bisht, gname=Mohit]{Mohit Singh Bisht}
\affiliation{Indian Centre For Space Physics,
466, Barakhola, Singabari Road, Netai Nagar, Kolkata, West Bengal, 700099, India}
\email{mohitsinghbisht742@gmail.com}

\begin{abstract}

We present a Gaia DR3 analysis of the intermediate-age open clusters NGC~2192 and Trumpler~12, which are located in distinct Galactic environments. Our methodology integrates probabilistic membership determination, Bayesian Markov Chain Monte Carlo (MCMC) isochrone fitting, structural characterization, Gaia XP cross-validation, binary system identification, and Galactic orbit integration to examine cluster properties and evolutionary histories. Based on high-probability members, we identify 674 members in NGC~2192 and 2089 in Trumpler~12. The Bayesian analysis yields cluster ages of $\log(t/{\rm yr}) = 9.08^{+0.12}_{-0.12}$ for NGC 2192 and $8.98^{+0.19}_{-0.16}$ for Trumpler~12, with heliocentric distances of $3615^{+70}_{-90}$ pc and $2990^{+210}_{-200}$ pc, respectively. Gaia XP-derived estimates of extinction, metallicity, and distance are broadly consistent with the MCMC results. NGC~2192 and Trumpler~12 display distinct structural characteristics and binary fractions of $0.410\pm0.019$ and $0.398\pm0.011$, respectively. Their mass functions exhibit radial variations, with flatter slopes toward the cluster centers, consistent with mass segregation. Galactic orbit integration indicates low-eccentricity disk orbits but distinct orbital environments: NGC~2192 resides in the outer disk, while Trumpler~12 follows an orbit near the solar neighborhood. The inferred birth radii are $11.91\pm0.66$ kpc for NGC~2192 and $8.04\pm0.23$ kpc for Trumpler~12. These estimates depend on the adopted Galactic potential and orbital integration and should not be interpreted as direct measurements of radial migration. Both clusters have evolved over multiple relaxation times, indicating that internal dynamical processes have shaped their stellar distributions. These findings demonstrate how homogeneous Gaia data, combined with Bayesian, structural, and orbital analyses, elucidate the interplay between internal dynamical evolution and the Galactic environment.
\end{abstract}



\section{Introduction}

Open clusters (OCs) serve as fundamental laboratories for investigating stellar evolution and the dynamical evolution of stellar systems in the Galactic disk \citep{Krumholz2019, Cantat-Gaudin2022}. Because their member stars are believed to have formed from the same molecular cloud, they share nearly identical ages, initial chemical compositions, and distances, making them ideal test beds for stellar evolutionary models and valuable tracers of Galactic disk formation and evolution \citep{Spina2021, Cantat-Gaudin2022}. 

Intermediate-age clusters ($\sim$1 Gyr) are particularly valuable in this context, as their stellar populations have evolved sufficiently for the cumulative effects of internal dynamical processes to become observable. In particular, two-body relaxation can redistribute energy among cluster members, producing mass segregation and preferential escape of low-mass stars and thereby progressively modifying the cluster's radial structure and mass function \citep{Bonatto2005}. At the same time, external perturbations arising from the Galactic tidal field, spiral-arm passages, and encounters with giant molecular clouds can contribute to the gradual mass loss and eventual dissolution of OCs \citep{Lamers2005, Lamers2006}. Consequently, determining their fundamental astrophysical and structural parameters, together with indicators of their dynamical state, is essential for understanding both their internal evolution and their interaction with the Galactic environment \citep{joshi2016open, angelo2019investigating, angelo2023enlightening, ishchenko2025dynamical}.

The unprecedented astrometric and photometric precision of the Gaia mission \citep{Gaia_mission2016} has revolutionized the study of Galactic OCs by providing homogeneous measurements of positions, parallaxes, proper motions, and broad-band photometry for more than one billion stars \citep{Gaia2016, Brown2021, Vallenari2023}. These data enable reliable membership determination and substantially improve the derivation of fundamental cluster parameters, including age, distance, extinction, structural properties, and kinematics. Recent homogeneous analyses based on Gaia data have greatly expanded our knowledge of Galactic OCs and their spatial, kinematic, and evolutionary distributions \citep{CantatGaudin2020, Hunt2023}.

Despite these advances, deriving accurate astrophysical parameters remains challenging because classical isochrone fitting suffers from strong degeneracies among age, metallicity, distance, and interstellar extinction \citep[e.g.,][]{Bilir2010, Yontan2015, Bostanci2015, Bostanci2018, Ak2016, Gokmen2023}. Bayesian inference combined with Markov Chain Monte Carlo (MCMC) sampling provides a statistically robust framework for exploring this multidimensional parameter space, yielding reliable posterior probability distributions and realistic uncertainty estimates for the derived parameters \citep{Jorgensen2005, ForemanMackey2013, zeng2025comprehensive}. Such approaches have become increasingly important for deriving homogeneous and statistically consistent cluster parameters from modern astronomical surveys.

{\bf NGC 2192} is an intermediate- to old-age OC located in the outer Galactic disk. A detailed CCD photometric study by \citet{Tapia2010} provided $UBV(RI)_{\rm C}$ data and estimated its fundamental parameters, including an age of $\log(t) \approx 9.15$ ($\sim$1.4 Gyr), a distance of $\sim$3.5 kpc, and reddening $E(B-V) \approx 0.16$ mag, along with a subsolar metallicity ([Fe/H] $\approx -0.31$ dex). More recently, \citet{belwal2026time} estimated a radius of $8.10 \pm 1.50$ pc, a distance of $d = 3.85^{+0.56}_{-0.43}$ kpc, and an age of $1.12 \pm 0.129$ Gyr for NGC 2192. Beyond this study, the cluster has primarily appeared in large compilations of OC parameters, such as the DAML02 catalog \citep{Dias2002}, and in statistical analyses of Galactic OCs \citep{Kharchenko2013, Netopil2015}, where its parameters show some dispersion across methodologies. However, no comprehensive study has combined modern astrometric data with detailed structural or stellar population analyses for this cluster.

\citet{belwal2026time} presented a Gaia-based membership and structural analysis of NGC 2192, providing an important reference for its stellar population and structural properties. Building on this work, the present study places NGC 2192 in a comparative framework with Trumpler 12, applying a homogeneous analysis to investigate their structural properties, photometric binary populations, luminosity and mass functions, radial mass segregation, relaxation times, and Galactic orbital characteristics. While the results for NGC 2192 provide a consistency check against previous determinations, the study's main contribution is a comparative investigation of the two clusters, including their internal dynamical properties and inferred orbital histories within the Milky Way. Trumpler 12 provides a valuable counterpart because the literature has characterized its stellar population and dynamical properties less extensively. The comparison also lets us examine how much the clusters' present-day dynamical properties and inferred birth radii differ within the adopted Galactic potential.

{\bf Trumpler 12} remains comparatively less explored. Most available information comes from early catalogues \citep{Trumpler1930}, subsequent large-scale compilations such as the DAML02 database \citep{Dias2002}, and homogeneous parameter studies based on all-sky surveys \citep{Kharchenko2013}. Unlike many well-studied OCs, Trumpler 12 lacks dedicated deep photometric or spectroscopic investigations, and its fundamental parameters such as age, distance, and reddening remain uncertain and model-dependent. Consequently, the literature has poorly constrained its physical nature and evolutionary status.

Although NGC~2192 and Trumpler~12 share comparable intermediate ages, they occupy distinct Galactic environments, making them suitable laboratories for investigating how Galactic location influences cluster evolution. NGC~2192 resides in the outer Galactic disk, whereas Trumpler~12 is located closer to the solar neighbourhood. A comparative analysis of these OCs, therefore, provides an opportunity to investigate how internal dynamical evolution and external Galactic effects jointly influence the structural properties, stellar populations, and orbital evolution of OCs.

In this paper, we present a homogeneous analysis of NGC~2192 and Trumpler~12 using Gaia DR3 observations and a Bayesian inference framework. We determine probable cluster members and consistently derive their structural and astrophysical parameters, placing the results for NGC~2192 in the context of previous studies. We further investigate the clusters' photometric binary populations, luminosity and mass functions, radial distributions of stellar populations, and dynamical evolution through estimates of their relaxation times. By applying the same analysis framework to both clusters, we provide a comparative assessment of their present-day properties and dynamical states. Finally, we integrate their Galactic orbits to characterize their orbital properties and estimate their birth radii within the adopted Galactic potential. Comparing present-day guiding radii with inferred birth radii yields estimates of radial displacement, while acknowledging the model dependence of these estimates and the limitations of backward orbit integrations as evidence for radial migration.

The paper is organized as follows. Section~\ref{sec:data} describes the \textit{Gaia} DR3 data and the selection of the stellar samples, while Section~\ref{sec:membership} presents the membership analysis and determines the cluster centres. Section~\ref{sec:stru_para} investigates the structural properties of NGC~2192 and Trumpler~12 through their radial density profiles. Section~\ref{sec:MCMC} derives the fundamental astrophysical parameters using Bayesian MCMC isochrone fitting, followed by independent validation with Gaia XP spectrophotometric estimates and an analysis of the photometric binary fractions. Section~\ref{sec:orbit} examines the kinematic properties and Galactic orbits of the two clusters, including their inferred birth radii and model-dependent radial displacements. Section~\ref{sec:lf_mf} investigates their dynamical behaviour through the luminosity and mass functions, relaxation times, and radial mass segregation. Section~\ref{sec:discussion} discusses the results in the context of previous studies and considers the combined effects of internal dynamical evolution and the Galactic environment. Finally, Section~\ref{sec:conclusion} summarizes the principal results and conclusions. Appendices~\ref{app:phot_compl} and~\ref{app:rv} provide additional details on photometric quality and the adopted magnitude limits, and on the radial-velocity measurements, respectively.

\section{Data} 
\label{sec:data}

The \textit{Gaia} mission has revolutionized the study of Galactic stellar populations by providing high-precision astrometric and photometric measurements for more than one billion sources \citep{Gaia2016, Gaia2018, Brown2021}. The Gaia DR3 catalog \citep{GaiaCollaboration2023} includes positions ($\alpha$, $\delta$), trigonometric parallaxes ($\varpi$), proper-motion components ($\mu_{\alpha}\cos\delta$, $\mu_{\delta}$), and broad-band photometry in the $G$, $G_{\rm BP}$, and $G_{\rm RP}$ passbands, enabling reliable membership determination and accurate estimation of the structural and astrophysical properties of OCs. We retrieved Gaia DR3 sources within a $20^{\prime}$ radius centred on NGC~2192 and Trumpler~12. To ensure reliable astrometric solutions, we retained only stars with Re-normalized Unit Weight Error (RUWE) $\leq 1.4$ \citep{Lindegren2021}, positive parallaxes, and $G \leq 20.1$ mag. We first selected stars using literature values of cluster parallaxes and proper motions to reduce field-star contamination. The resulting high-quality sample forms the basis for the subsequent membership determination, Bayesian isochrone fitting, structural analysis, mass-function determination, and Galactic orbital analysis presented in this study.

\begin{figure*}[!ht]
    \centering
    \includegraphics[width=0.45\linewidth]{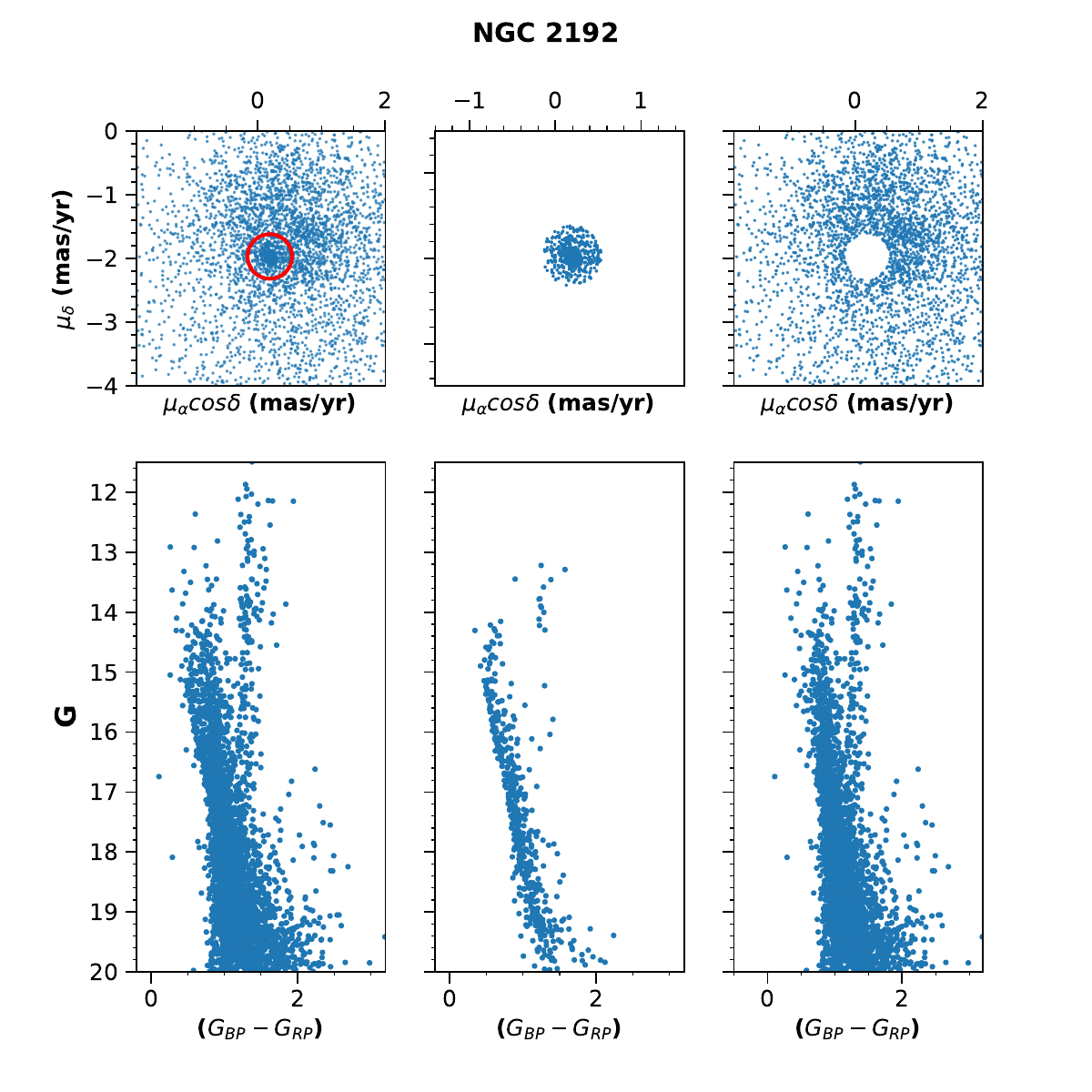}
    \includegraphics[width=0.45\linewidth]{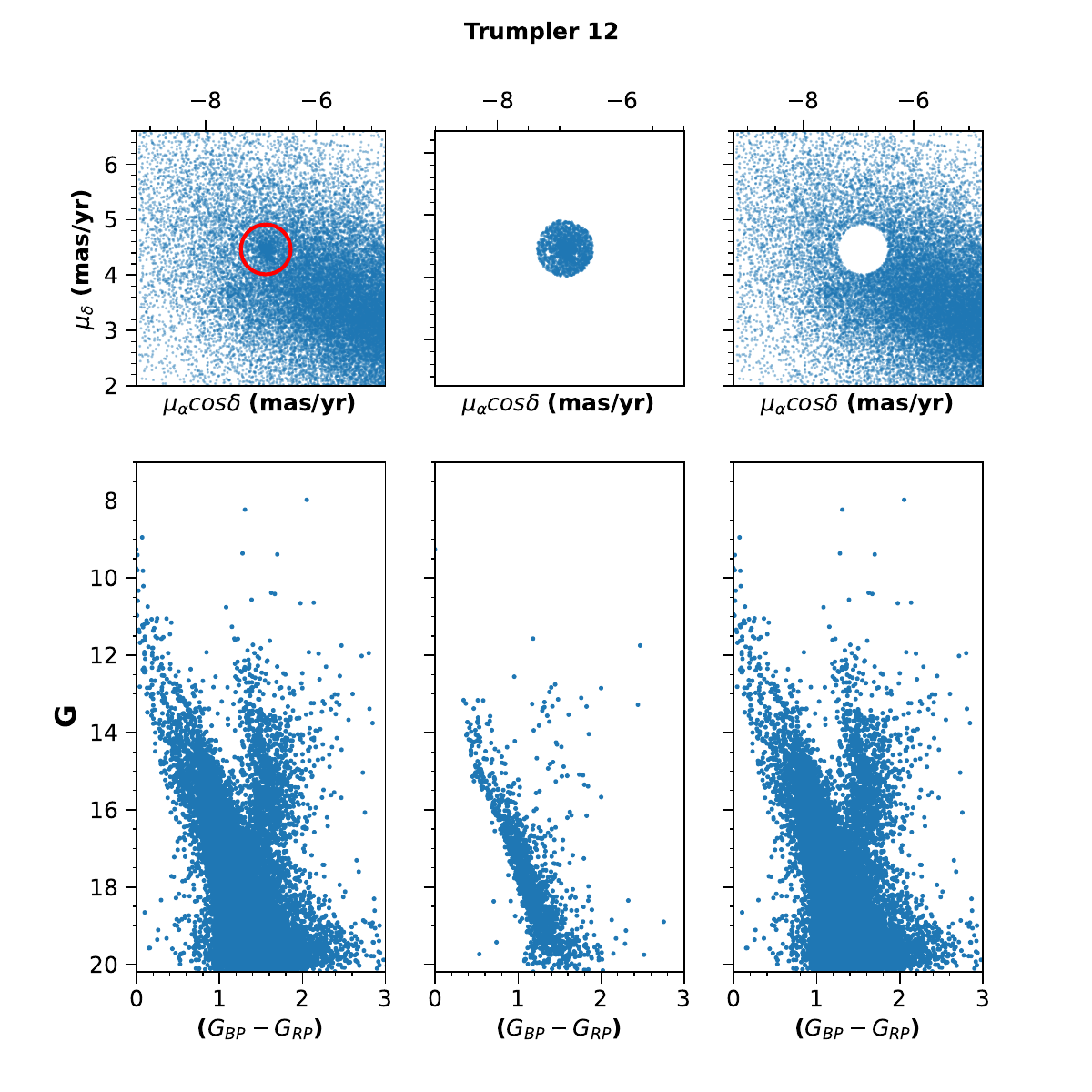}
    \caption{Proper motion and parallax distributions (top panels) and corresponding color–magnitude diagrams (bottom panels) for NGC 2192 (left) and Trumpler 12 (right). The red circles highlight the cluster overdensities in proper motion space, and the CMDs illustrate the stellar populations after applying astrometric selection criteria.}
    \label{fig:charts}
\end{figure*}

We examined the magnitude dependence of the Gaia DR3 photometric uncertainties to assess the photometric quality of the selected sample. The uncertainties increase toward fainter magnitudes, with a noticeable degradation beyond $G \approx 19$~mag. We adopted $G \leq 20.1$~mag as the faint limit for the initial Gaia DR3 sample used in the membership analysis and other analyses requiring the broader astrometric sample. For the luminosity- and mass-function analyses, we adopted a brighter limit of $G \leq 19$~mag to reduce the effects of increasing photometric uncertainties and magnitude-dependent incompleteness on the derived stellar counts. The magnitude limits therefore follow the requirements of the respective analyses; the $G=19$~mag limit should be regarded as a conservative analysis limit motivated by photometric quality, rather than a directly measured completeness limit. Appendix~\ref{app:phot_compl} provides further details on the photometric-error behaviour and the adopted magnitude limits.

\section{Membership Analysis}
\label{sec:membership}
Reliable membership determination is essential to derive accurate astrophysical and dynamical parameters for OCs. Because both NGC~2192 and Trumpler~12 are projected against rich Galactic stellar fields, the observed samples suffer significant contamination from foreground and background stars. To minimize this contamination and obtain a clean sample of cluster members, we used the maximum-likelihood membership method of \citet{BalaguerNez1998DeterminationOP}, a generalized form of the classical \citet{sanders1971improved} approach based on the two-component Gaussian model of \citet{vasilevskis1958relative}. This method has been successfully applied in several recent Gaia-based studies of Galactic OCs.

The membership analysis was performed using the Gaia DR3 astrometric parameters, namely proper-motion components ($\mu_{\alpha}\cos\delta$, $\mu_{\delta}$) and trigonometric parallaxes ($\varpi$), together with their associated uncertainties. We modelled the distributions of cluster and field stars separately in astrometric parameter space, and calculated each star's membership probability as the ratio of the cluster frequency distribution to the total distribution. We assigned high membership probabilities to stars with astrometric properties consistent with the cluster population, while field stars received lower probabilities.

\begin{figure*}[!t]
    \centering
    \includegraphics[width=0.70\linewidth]{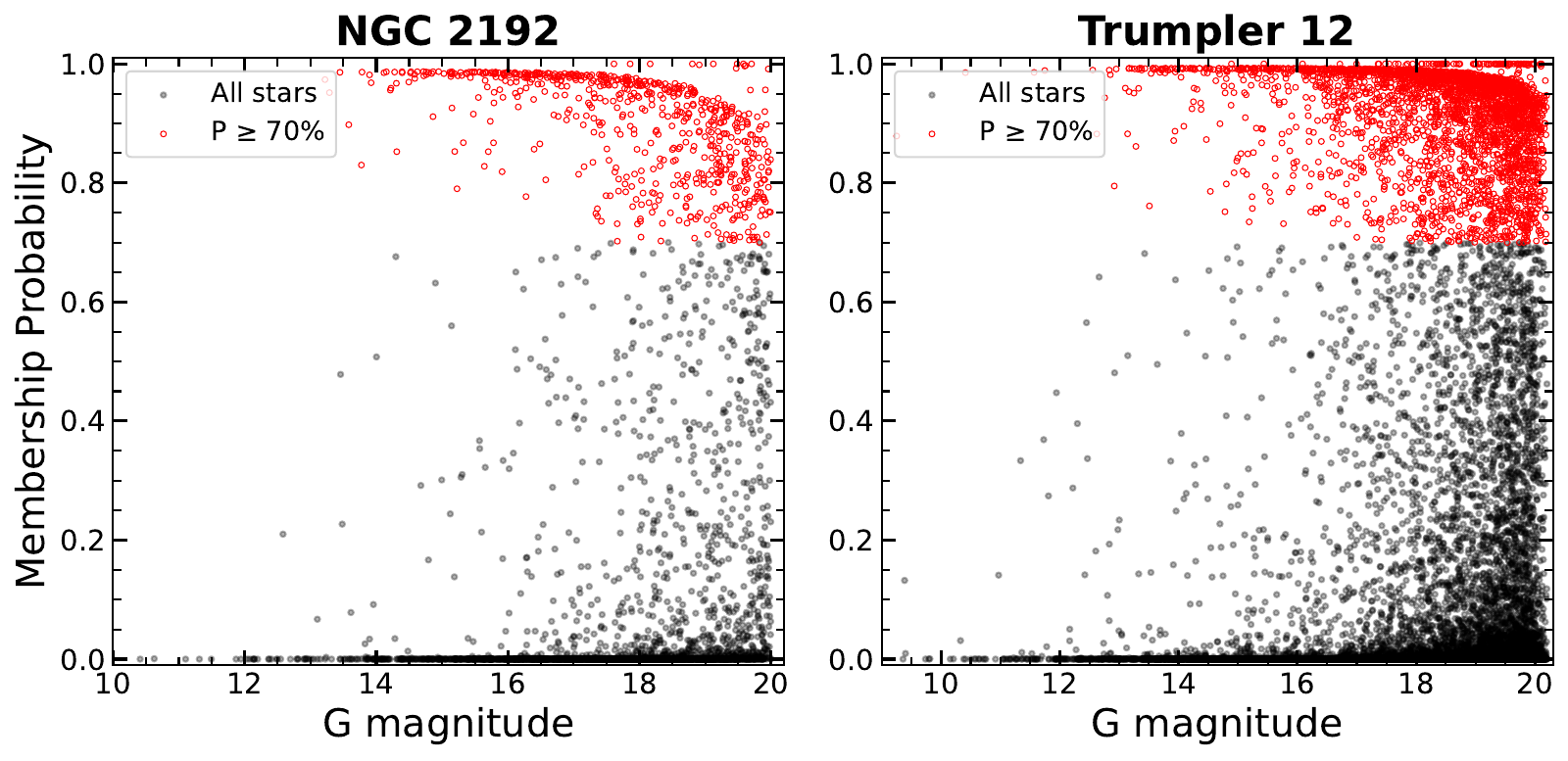}
    \caption{Membership probability as a function of Gaia $G$ magnitude for NGC~2192 and Trumpler~12. Grey points represent all stars within the analysed field, while red points denote stars with membership probabilities $P \geq 70\%$. The adopted membership criterion effectively separates the probable cluster members from the field-star population.}
    \label{fig:prob_gmag}
\end{figure*}


We discussed this method in \citet{bisht2022deep, belwal2024exploring, bisht2025dynamical} for calculating the membership probability of stars in the cluster region. We define a circular region around the concentrated clustering region in proper motion space; the radius of the circle is based on $r = \sqrt{r_{0}^{2} + \sigma^{2}}$, where $r_{0}$ is based on visual inspection and $\sigma$ is the error in proper motion. We have chosen the radii of each circle as 0.45 and 0.55 mas yr$^{-1}$ for NGC 2192 and Trumpler~12, respectively. Figure \ref{fig:charts} presents the vector point diagram (VPD) for both clusters.

After selecting stars within the VPD circle, we applied an additional selection criterion based on the mean parallax. We calculated the arithmetic mean parallax for stars within the VPD circle with G magnitudes brighter than 20 mag. We consider a star a probable cluster member if its parallax angle is within $3\sigma$ of the mean parallax. This gives the final sample of probable cluster members. We plotted histograms for each cluster to estimate mean proper-motion values. We fitted a Gaussian function to the proper-motion histograms ($\mu_{\alpha} \cos \delta$, $\mu_{\delta}$), yielding the mean values and standard deviations for each cluster. The estimated mean proper-motion components (in mas~yr$^{-1}$) are as follows: ($0.19, -1.96$) for NGC~2192 and ($-6.91, 4.46$) for Trumpler~12. The corresponding intrisic proper motions dispersions ($\sigma_{\rm c}$) are 0.11 and 0.18 mas~yr$^{-1}$, distances 3788, and 3280~pc, respectively adopted from \citet{Hunt2023}. We adopted a radial velocity dispersion of 1~km~s$^{-1}$, following \citet{girard1989relative}.

\begin{figure*}
    \centering
    \includegraphics[width=0.4\linewidth]{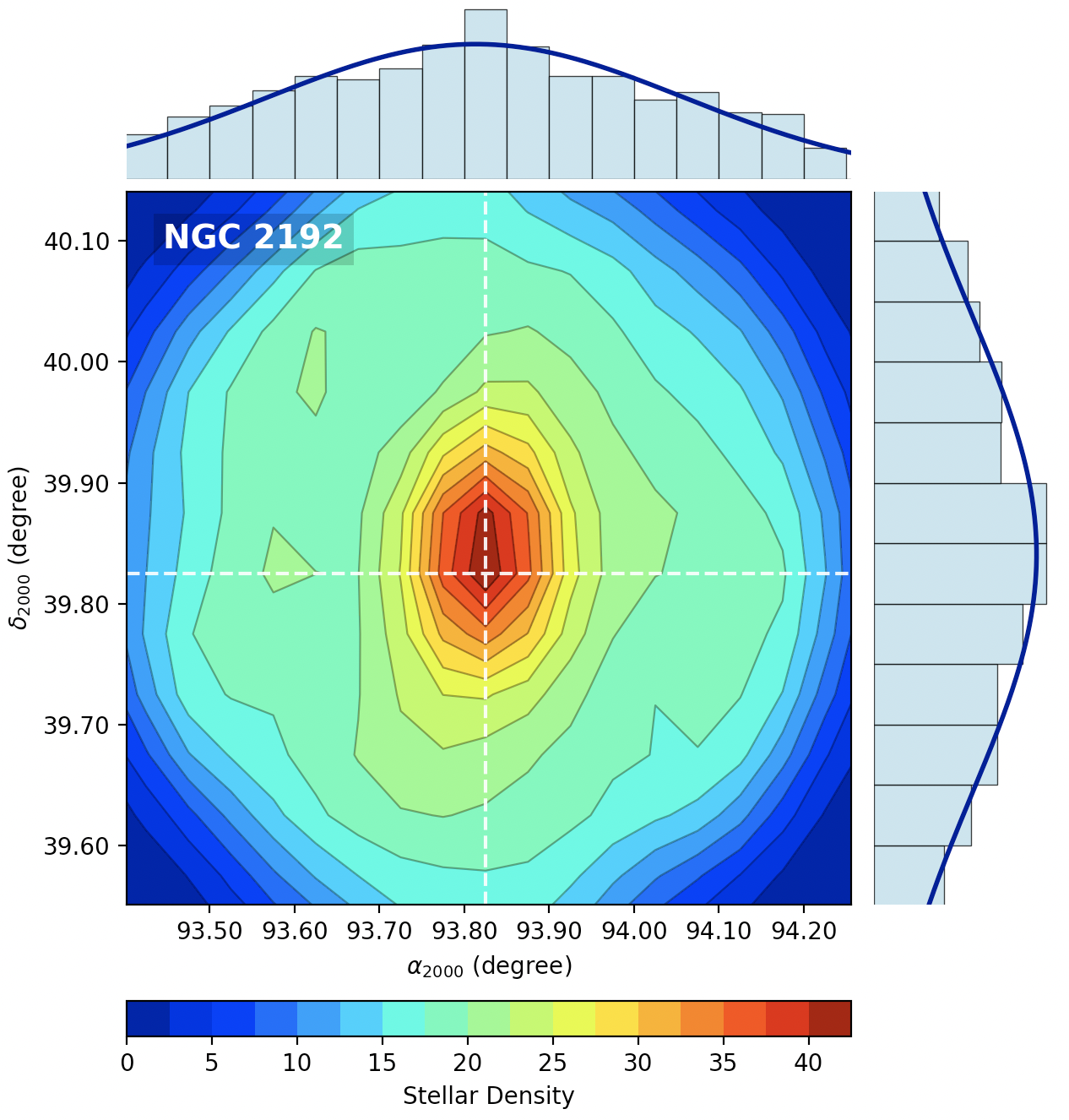}
    \includegraphics[width=0.4\linewidth]{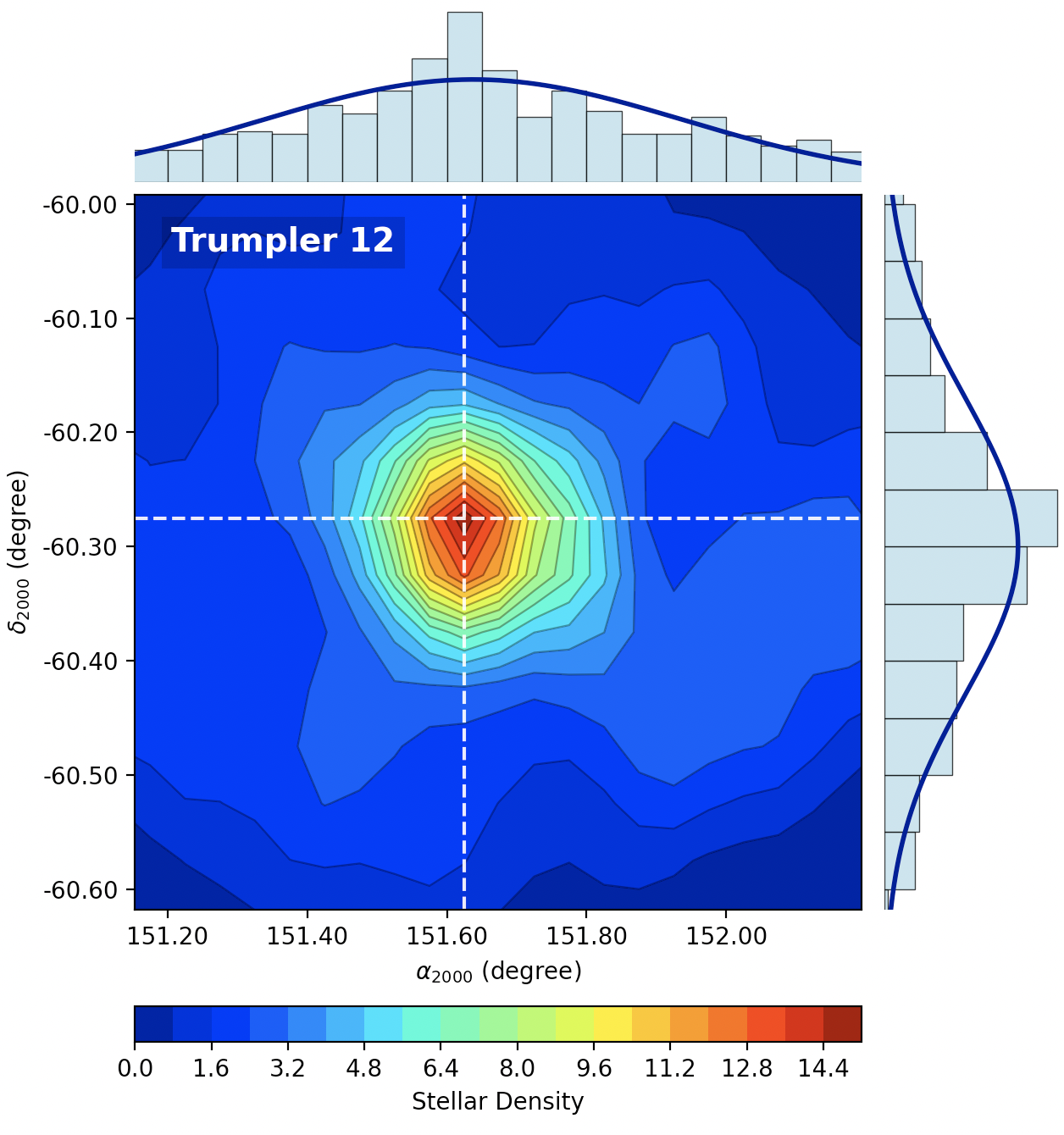}
    \caption{Two-dimensional stellar density maps of NGC~2192 and Trumpler~12. The upper panels show histograms of right ascension ($\alpha$), while the side panels show histograms of declination ($\delta$). The solid curves represent the Gaussian fits to the corresponding distributions.}
    \label{fig:cluster_centers}
\end{figure*}

For the field-star population, the proper-motion centroids ($\mu_{\rm xf}$, $\mu_{\rm yf}$) were determined as (0.53, $-1.63$) and ($-5.50$, 3.48) mas yr$^{-1}$ for the two clusters, respectively, while the corresponding intrinsic proper motions dispersions ($\sigma_{\rm xf}$, $\sigma_{\rm yf}$) were estimated as (0.72, 0.92) and (1.20, 1.00) mas yr$^{-1}$. These parameters characterize the distribution of contaminating field stars in the vector-point diagram and, together with the cluster proper-motion distribution, were used to statistically distinguish probable cluster members from the surrounding field population. We calculated membership probabilities following the formalism described by \citet{yadav2013proper}, in which the cluster and field populations are represented by their respective proper-motion probability distribution functions, and the probability that each star belongs to the cluster is evaluated accordingly. This approach provides a quantitative measure of membership by accounting for each star's position relative to the cluster and field proper-motion distributions. To construct a reliable sample for subsequent analysis, we adopted a membership probability threshold of $P \geq 70\%$. Applying this criterion, we identified 674 and 2089 probable member stars in both OCs, respectively. The membership probability and $G$-magnitude distributions of these stars are shown in Figure~\ref{fig:prob_gmag}. We then used these high-probability members to determine the clusters' fundamental and dynamical properties.

Regarding the membership probability threshold, we adopted a cutoff of 70$\%$ to select high-confidence cluster members. This threshold is widely used in the literature \citep[e.g.,][]{castro2019hunting, bisht2019mass, bisht2020comprehensive, sariya2021comprehensive, Tasdemir2026, rangwal2023investigating, belwal2025unveiling} as it balances maximizing completeness with minimizing field-star contamination. We also tested thresholds between 50$\%$ and 90$\%$, finding that lower thresholds include more faint members but increase contamination, whereas higher thresholds reduce contamination but exclude some genuine faint members. Thus, 70$\%$ provides an optimal compromise between completeness and field-star contamination.

For these $P_{\rm mem}\geq70\%$ probable members, we examined the distributions of parallax and the two proper-motion components, $\mu_{\alpha*}=\mu_{\alpha}\cos\delta$ and $\mu_{\delta}$. We fitted Gaussian functions to these distributions to estimate their mean values and associated uncertainties.

For NGC~2192, the mean parallax is $0.228\pm0.067$~mas. The mean proper motions are $0.188\pm0.105$~mas~yr$^{-1}$ in $\mu_{\alpha*}$ and $-1.963\pm0.144$~mas~yr$^{-1}$ in $\mu_{\delta}$. Trumpler~12 has a mean parallax of $0.269\pm0.070$~mas, with mean proper motions of $-6.878\pm0.358$~mas~yr$^{-1}$ and $4.459\pm0.347$~mas~yr$^{-1}$ in $\mu_{\alpha*}$ and $\mu_{\delta}$, respectively. The proper-motion distributions show a clear concentration around these mean values, while the parallax distributions are also relatively compact. This indicates that the selected stars share a coherent astrometric motion and supports their identification as members of the respective clusters.

We determined the cluster centres from the stellar density distributions on the sky. For each cluster, we constructed one-dimensional histograms of the Gaia DR3 right ascension and declination values and fitted Gaussian functions to the resulting stellar-count distributions. We adopted the peaks of these fits as the cluster centres. For NGC~2192, the centre is located at $\alpha=06^{\rm h}15^{\rm m}18^{\rm s}.0$ and $\delta=+39^\circ49'41''.2$, corresponding to Galactic coordinates $l=173^\circ.4409$ and $b=+10^\circ.6452$. For Trumpler~12, the centre is at $\alpha=10^{\rm h}06^{\rm m}30^{\rm s}.2$ and $\delta=-60^\circ16'52''.7$, with $l=283^\circ.8188$ and $b=-3^\circ.6814$. The adopted centres mark the highest-density regions of both OCs and are shown in Figure~\ref{fig:cluster_centers}.

\section{Determination of the Structural Parameters}
\label{sec:stru_para}

To investigate the structural properties of NGC~2192 and Trumpler~12, we constructed their radial density profiles (RDPs). These profiles show how stellar surface density changes with distance from the cluster centre and allow us to characterise the clusters' central concentration and radial extent.

\begin{figure*}
\centering
\includegraphics[width=0.48\linewidth]{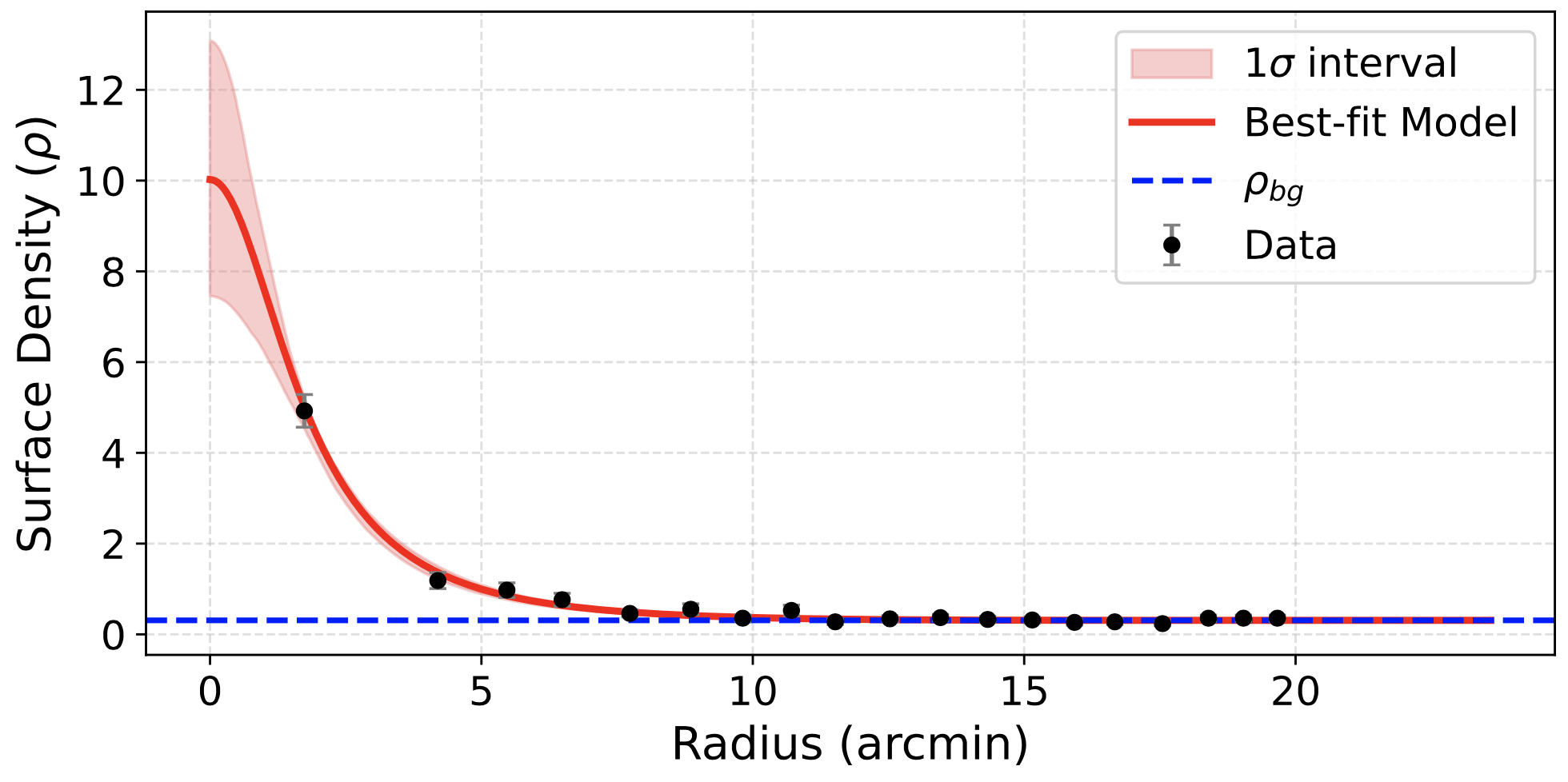}
\includegraphics[width=0.48\linewidth]{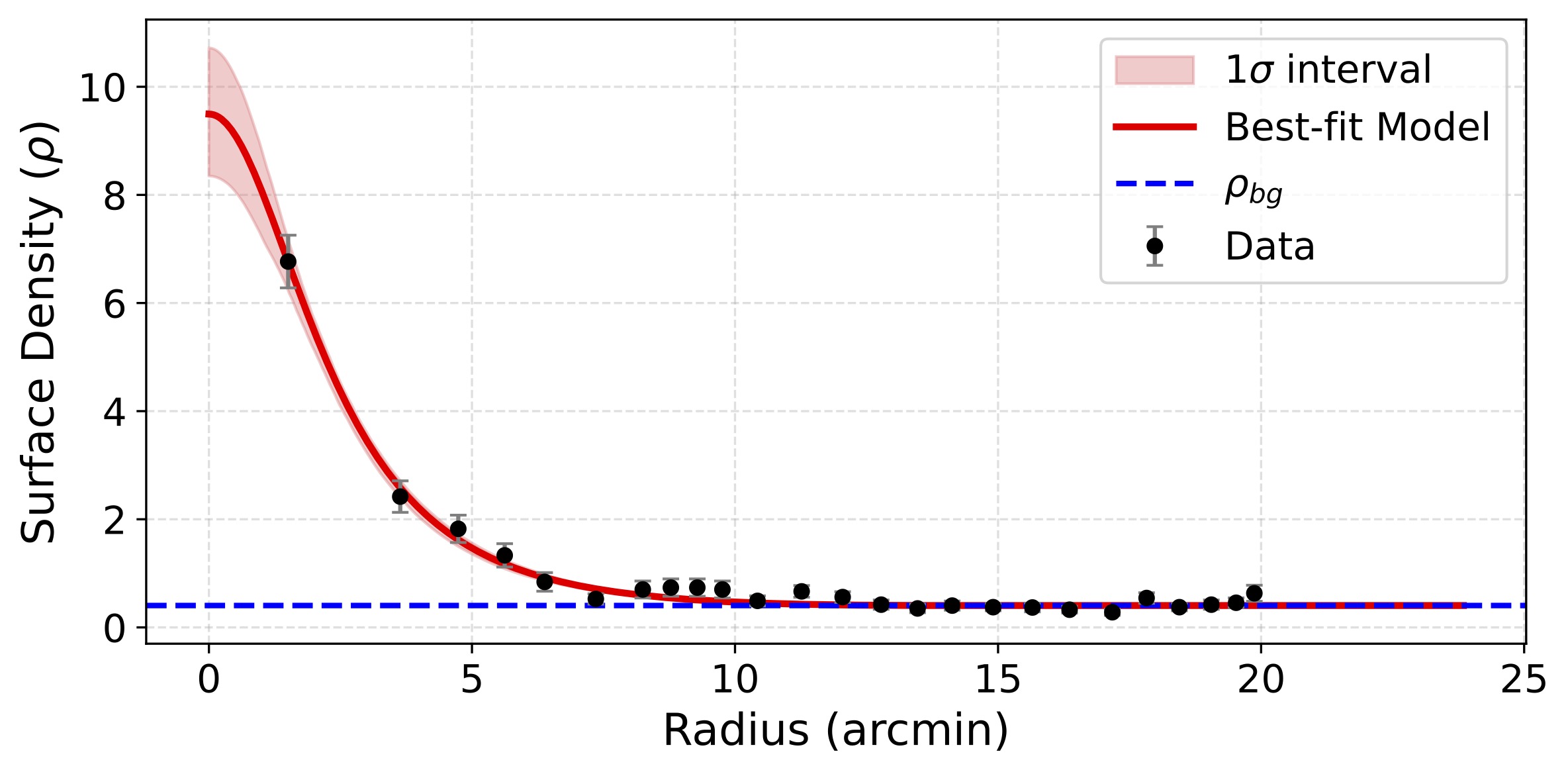}\
\includegraphics[width=0.45\linewidth]{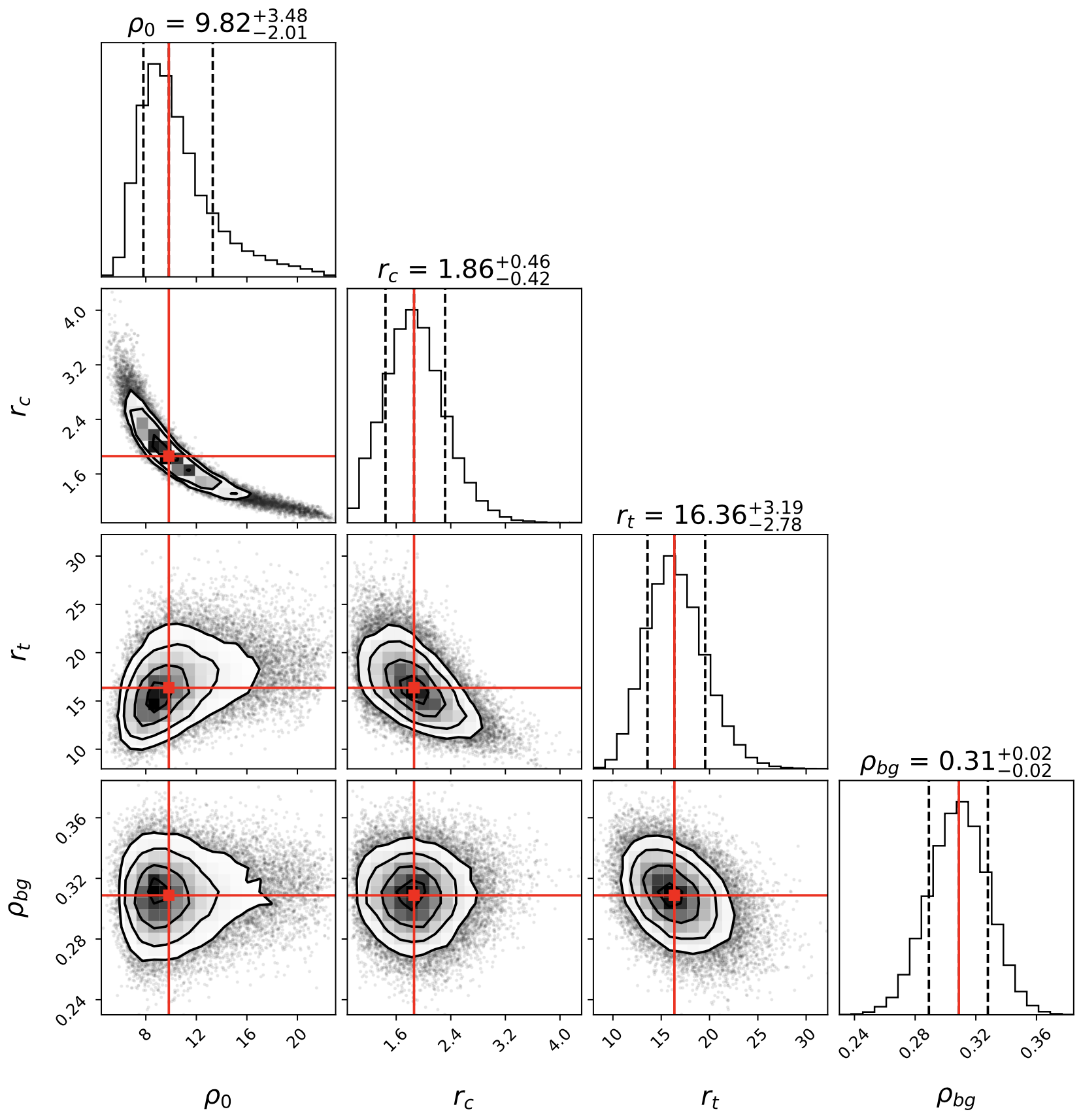}
\includegraphics[width=0.45\linewidth]{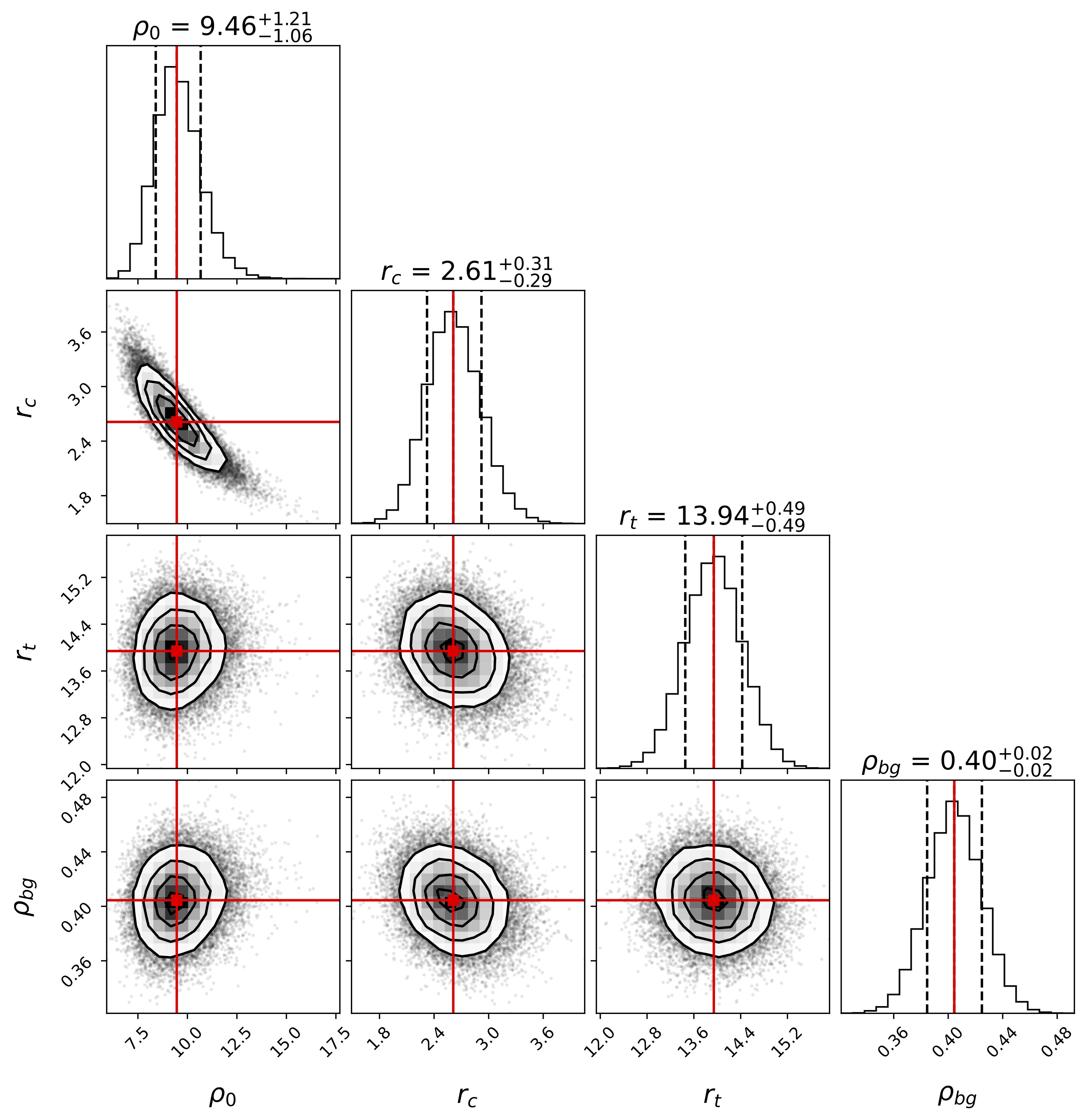}
\caption{The RDPs of NGC~2192 (left) and Trumpler~12 (right). In the upper panels, black points with error bars represent the observed stellar surface densities, the solid red curves show the best-fitting King models, and the dashed blue lines indicate the background density levels. The lower panels show the posterior distributions of the structural parameters, $\rho_0$, $r_{\rm c}$, $r_{\rm t}$, and $\rho_{\rm bg}$, obtained from the MCMC analysis. The red lines indicate the median values of the corresponding posterior distributions, while the dashed lines mark the adopted $1\sigma$ credible intervals.}
\label{fig:RDP}
\end{figure*}

We constructed the RDPs using the selected cluster members and present them in Figure~\ref{fig:RDP}. We divided the observed regions into concentric annuli centred on the adopted cluster centres, with a radial step of 1 arcmin. The stellar surface density in each annulus was calculated as
$\rho_i = N_i/A_i$, where $N_i$ is the number of stars within the $i$-th annulus and $A_i$ is its area in arcmin$^{2}$. We estimated the corresponding uncertainties assuming Poisson statistics, such that $\sigma_{\rho_i} = \sqrt{N_i}/A_i$. We define the cluster radius, $r_{\rm t}$, as the tidal radius of the fitted density profile.

To describe the observed RDPs, we used the empirical King surface-density profile \citep{King62},
\begin{equation}
\rho(r) = \rho_{\rm bg} + \rho_0 \left[\frac{1}{\sqrt{1+(r/r_{\rm c})^2}} - \frac{1}{\sqrt{1+(r_{\rm t}/r_{\rm c})^2}}\right]^2 ,
\end{equation}
where $\rho_{\rm bg}$ is the background stellar density, $\rho_0$ is the central density parameter, $r_{\rm c}$ is the core radius, and $r_{\rm t}$ is the tidal radius. The model, therefore, includes both the core and tidal radii in the fitting procedure.

The model parameters were constrained within a Bayesian framework using the likelihood
\begin{equation}
\ln \mathcal{L} = -\frac{1}{2}\sum_i \left(\frac{\rho_i-\rho_{i,\mathrm{model}}}{\sigma_{\rho_i}}\right)^2 .
\end{equation}

We sampled the posterior distributions of $\rho_0$, $r_{\rm c}$, $r_{\rm t}$, and $\rho_{\rm bg}$ using the \texttt{emcee} MCMC algorithm \citep{emcee} and adopted uniform priors for the fitted parameters. For both clusters, we constrained the limiting radius, $r_{\rm t}$, to not exceed the outer boundary of the analysed field, as the available data do not provide sufficient constraints beyond this radius. We used 5000 walkers and discarded the first 1000 steps as the burn-in phase. We assessed chain convergence using the Gelman--Rubin diagnostic \citep{gelman1992}. Figure~\ref {fig:RDP} shows the resulting RDPs, best-fitting models, and posterior distributions. For NGC~2192, the posterior median estimates are $\rho_0 = 9.82^{+3.48}_{-2.01}$~stars~arcmin$^{-2}$,
$r_{\rm c} = 1.86^{+0.46}_{-0.42}$~arcmin,
$r_{\rm t} = 16.36^{+3.19}_{-2.78}$~arcmin, and
$\rho_{\rm bg} = 0.31 \pm 0.02$~stars~arcmin$^{-2}$.
For Trumpler~12, the corresponding values are
$\rho_0 = 9.46^{+1.21}_{-1.06}$~stars~arcmin$^{-2}$,
$r_{\rm c} = 2.61^{+0.31}_{-0.29}$~arcmin,
$r_{\rm t} = 13.94 \pm 0.49$~arcmin, and
$\rho_{\rm bg} = 0.40 \pm 0.02$~stars~arcmin$^{-2}$.
The quoted uncertainties represent the adopted 68\% credible intervals.

To further characterise the cluster structure, we calculated the concentration parameter as $C=\log(r_{\rm t}/r_{\rm c})$. The resulting values are $C=0.94$ for NGC~2192 and $C=0.73$ for Trumpler~12. The larger concentration parameter of NGC~2192 indicates a larger tidal-to-core radius ratio, corresponding to a more extended radial envelope relative to its core. This difference reflects the clusters' different structural configurations.

\section{Derivation of the Fundamental Astrophysical Parameters}
\label{sec:MCMC}

\begin{table*}[!ht]
\centering
\caption{Fundamental astrophysical parameters of NGC~2192 and Trumpler~12 derived from the Bayesian MCMC isochrone fitting. The table lists the cluster age, metallicity ($Z$), heliocentric distance ($d$), extinction in the Gaia $G$ band ($A_{\rm G}$), color excess $E(G_{\rm BP}-G_{\rm RP})$, true distance modulus ($\mu_0$), and apparent distance modulus ($\mu$). Ages are converted from $\log(t)$, $E(G_{\rm BP}-G_{\rm RP})$ is obtained from $A_{\rm G}/1.8626$, and the apparent distance modulus is calculated as $\mu=\mu_0+A_{\rm G}$.}
\label{tab:parameters}
\setlength{\tabcolsep}{8pt}
\begin{tabular}{lccccccc}
\hline
\multicolumn{8}{c}{MCMC PARSEC results}\\
\hline
Cluster & $\log(t)$ &  $Z$ & [Fe/H] & $d$  & $A_{\rm G}$ & $E(G_{\rm BP}-G_{\rm RP})$ & $\mu = \mu_0 + A_{\rm G}$ \\
       & (yr)       &      & (dex)  & (pc) & (mag)       & (mag)                      & (mag)                     \\
\hline
NGC 2192    & \textbf{$9.08^{+0.12}_{-0.12}$} & \textbf{$0.0088^{+0.0038}_{-0.0035}$} & $-0.25^{+0.14}_{-0.13}$ & \textbf{$3615^{+70}_{-90}$} & \textbf{$0.31^{+0.09}_{-0.08}$} & \textbf{$0.17^{+0.06}_{-0.04}$} & $13.10^{+0.25}_{-0.26}$ \\
Trumpler 12 & $8.98^{+0.19}_{-0.16}$ & \textbf{$0.0077^{+0.0017}_{-0.0016}$}& $-0.31^{+0.21}_{-0.25}$ & $2990^{+210}_{-200}$ & \textbf{$0.49^{+0.13}_{-0.11}$} & \textbf{$0.26^{+0.07}_{-0.06}$} & \textbf{$12.87^{+0.06}_{-0.07}$} \\
\hline
\multicolumn{8}{c}{Gaia-XP results}\\
\hline
Cluster & $A_{\rm V}$ &  $E(B-V)$ & [M/H]  & $d$  & $A_{\rm G}$ & $E(G_{\rm BP}-G_{\rm RP})$ & $\mu = \mu_0 + A_{\rm G}$ \\
       & (mag)        & (mag)     & (dex)  & (pc) & (mag)       & (mag)                      & (mag)                     \\
\hline
NGC 2192    & $0.36\pm 0.11$ & $0.12\pm 0.04$ & $-0.28\pm 0.11$ & $3333\pm 438$ & $0.31\pm 0.09$ & $0.17\pm 0.05$ & $12.93\pm 0.36$ \\
Trumpler 12 & $0.69\pm 0.20$ & $0.22\pm 0.06$ & $-0.30\pm 0.14$ & $3231\pm 480$ & $0.58\pm 0.17$ & $0.31\pm 0.08$ & $13.12\pm 0.47 $ \\
\hline

\end{tabular}

\medskip
\end{table*}

Accurately determining fundamental astrophysical parameters such as age, chemical composition, distance, and interstellar extinction is essential for constraining both the evolutionary status and Galactic context of OCs. However, these parameters are often affected by intrinsic degeneracies (e.g., between age, distance, and extinction) and observational uncertainties, which limit the reliability of traditional fitting approaches \citep[e.g.,][]{Bilir2006a, Bilir2006b, Bilir2016,  Karaali2011, Banks2020, Akbulut2021, Yontan2019, Yontan2021, Yontan2022, Yontan2023b, Yontan2023a, Cakmak2024, Karagoz2025}. To address these challenges, we adopt a Bayesian framework with MCMC sampling, enabling robust exploration of the multidimensional parameter space and yielding statistically meaningful uncertainties \citep[e.g.,][]{Tanik2025, Bilir2026, Canbay2026, Yontan2026, Tasdemir2026}.

In this study, we derive the fundamental astrophysical parameters of NGC~2192 and Trumpler~12 via PARSEC stellar evolutionary models \citep{Bressan2012}, ensuring consistency between theoretical isochrones and the observed Gaia photometry. We estimate the parameters by sampling from posterior probability distributions. To ensure the sampler explores the full reasonable parameter space without undue constraints, we used uniform priors for all free parameters within physically based limits. The likelihood function quantifies the agreement between observed and model magnitudes in the Gaia $G$, $G_{\rm BP}$, and $G_{\rm RP}$ bands. We used a Gaussian likelihood, which is well justified given that the Gaia DR3 photometric uncertainties for our selected high-signal-to-noise cluster members are well characterized and exhibit symmetric, normally distributed errors in magnitude space. The log-likelihood function is defined as:
\begin{equation}
\ln \mathcal{L}(\boldsymbol{\theta}) = - \frac{1}{2} \sum_{i=1}^{N_{\mathrm{stars}}} \sum_{X} \left[ \frac{(m_{X,i} - m^{\mathrm{mod}}_{X,i})^2}{\sigma_{X,i}^2} + \ln(2\pi \sigma_{X,i}^2) \right]
\end{equation}
Here, $m_{X,i}$ and $\sigma_{X,i}$ represent the observed magnitude and its uncertainty for the $i$-th star in filter $X$, while $m^{\mathrm{mod}}_{X,i}$ corresponds to the synthetic magnitude derived from the interpolated isochrone grid. The parameter vector $\boldsymbol{\theta}$ includes $\log(t/\mathrm{yr})$, metallicity ($Z$), heliocentric distance ($d$), and extinction in the Gaia $G$ band ($A_{\rm G}$).

To minimize contamination from field stars, we consider only sources with high membership probabilities. We derive the $G$- band extinction from the color excess using $A_{\rm G} = 1.8626 \times E(G_{\rm BP}-G_{\rm RP})$. The resulting reddening and extinction values are further transformed into the classical \textit{UBV} system through the relations $E(G_{\rm BP}-G_{\rm RP}) = 1.41 \times E(B-V)$ and $A_{\rm G} = 0.83627 \times A_{\rm V}$ \citep[e.g.][]{Canbay2023}.

\begin{figure*}[ht!]
\centering
\includegraphics[width=0.99\linewidth]{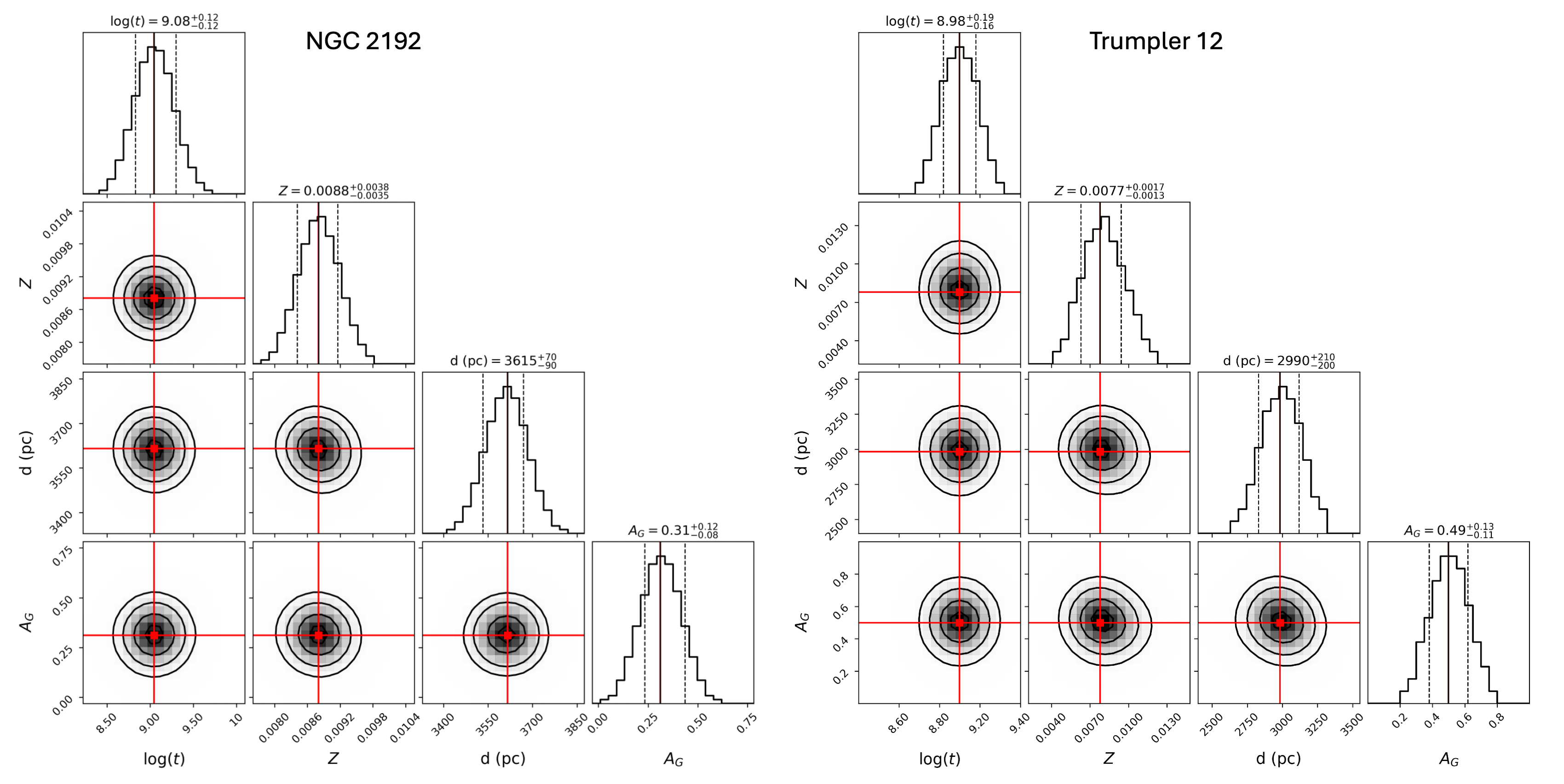}
\caption{Posterior probability distributions of the fundamental parameters obtained from the Bayesian MCMC isochrone fitting. The diagonal panels show the marginalized distributions of age, metallicity, distance, and extinction, while the off-diagonal panels illustrate parameter correlations and degeneracies. Red lines indicate the median values, while black dashed lines correspond to the 16th and 84th percentiles.}
\label{mcmc}
\end{figure*}

We sample the posterior distributions using the affine-invariant ensemble
sampler implemented in the \texttt{emcee} package \citep{emcee}, employing
a mixture of differential-evolution moves (\texttt{DEMove}, 75\%) and
differential-evolution snooker moves (\texttt{DESnookerMove}, 25\%). For each cluster we use $N_{\rm walkers}=64$ walkers, initialized in a small
Gaussian ball around initial parameter estimates derived from the observed photometry and parallax-based distance, and run each chain for
$N_{\rm steps}=10,000$ steps. We take the median of the resulting posterior
distributions as the final parameter estimates, with uncertainties defined
by the $16^{\rm th}$ and $84^{\rm th}$ percentiles, corresponding to
$1\sigma$ confidence intervals (Figure~\ref{mcmc}).

We converted the apparent distance moduli derived from the posterior distributions into heliocentric distances. Table~\ref{tab:parameters} lists the resulting values for NGC~2192 and Trumpler~12. For NGC~2192 and Trumpler~12, the MCMC analysis yields median and maximum log-likelihood values of $-0.93$ and $-0.23$, and $-0.91$ and $-0.22$, respectively. The corresponding differences of approximately 0.70 and 0.69 do not, by themselves, establish the extent of the acceptable parameter ranges. We therefore characterize the parameter estimates and their uncertainties using the marginal posterior distributions shown in Figure~\ref{mcmc}. These distributions are unimodal for both clusters, and the reported central values and credible intervals summarize the inferred parameter ranges.

An inspection of the resulting posterior distributions clearly illustrates the physical degeneracies inherent to this process. Specifically, we observe the expected strong covariance between age and extinction, as well as a secondary covariance between distance and metallicity. These correlations highlight the importance of jointly estimating the cluster parameters. The posterior distributions characterize their uncertainties and correlations within the adopted stellar models, likelihood, and priors; they do not, by themselves, imply improved precision relative to previous studies.

\begin{figure*}[ht!]
    \centering
    \includegraphics[width=0.46\linewidth]{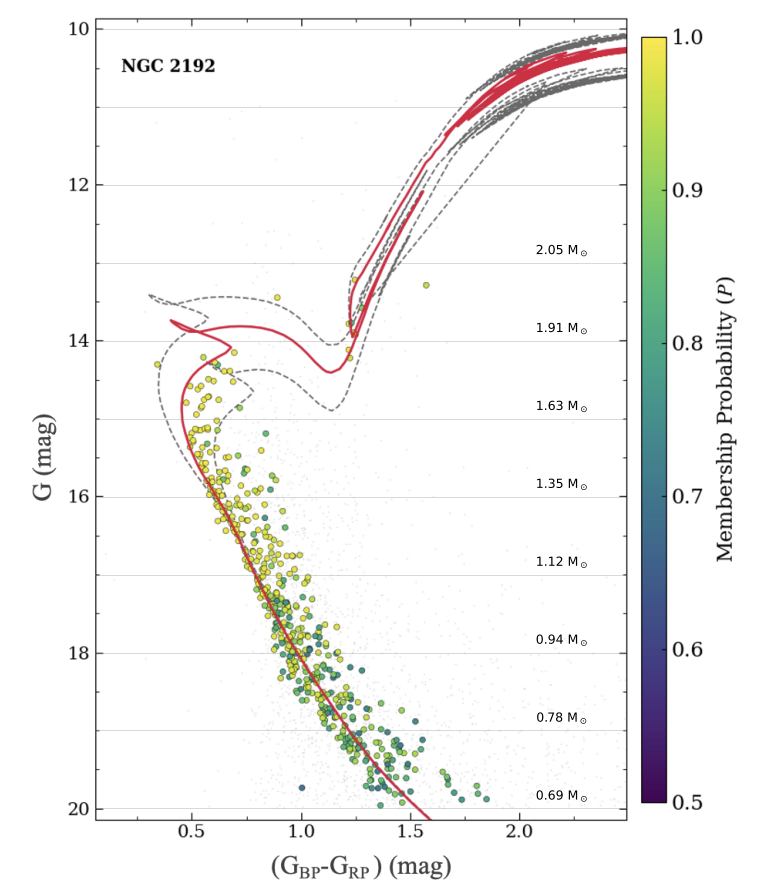}
    \includegraphics[width=0.44\linewidth]{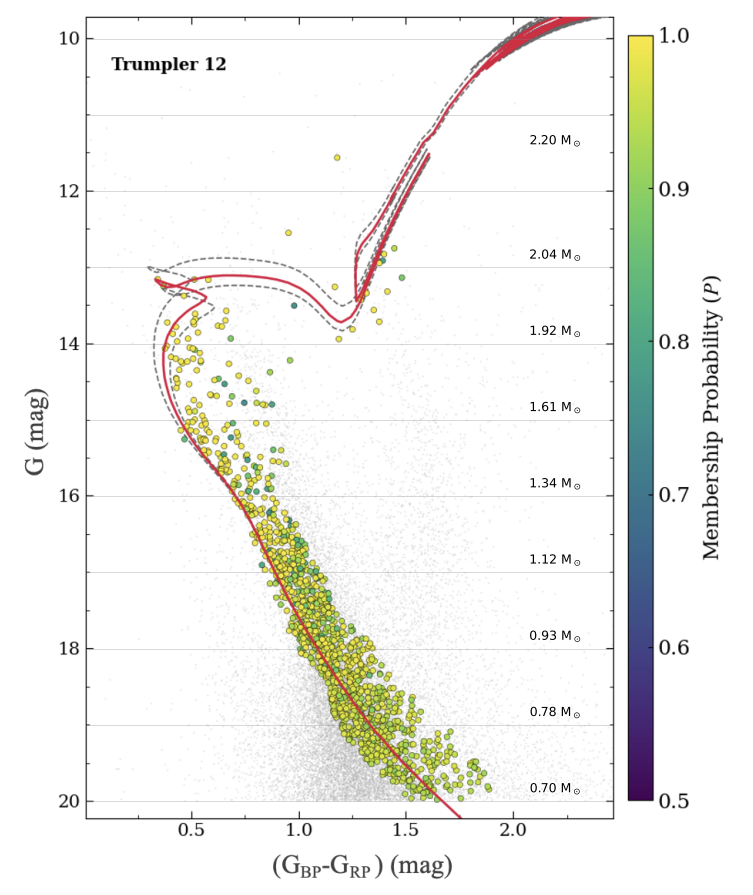}
    \caption{Gaia CMDs of NGC 2192 (left) and Trumpler 12 (right). Grey points represent stars within the analysed cluster regions, while colored symbols denote probable cluster members, color-coded by membership probability. The solid red curve shows the best-fit PARSEC isochrone from the Bayesian MCMC analysis. Dashed curves indicate the associated uncertainty range derived from the posterior distributions. Horizontal grey lines indicate 1-mag intervals in $G$, while the labels show the mean stellar mass ($M/M_{\odot}$) in each bin, derived from the PARSEC isochrone mass--luminosity relation.}
    \label{fig:cmd}
\end{figure*}

\begin{figure*}
\centering
\includegraphics[width=0.99\linewidth]{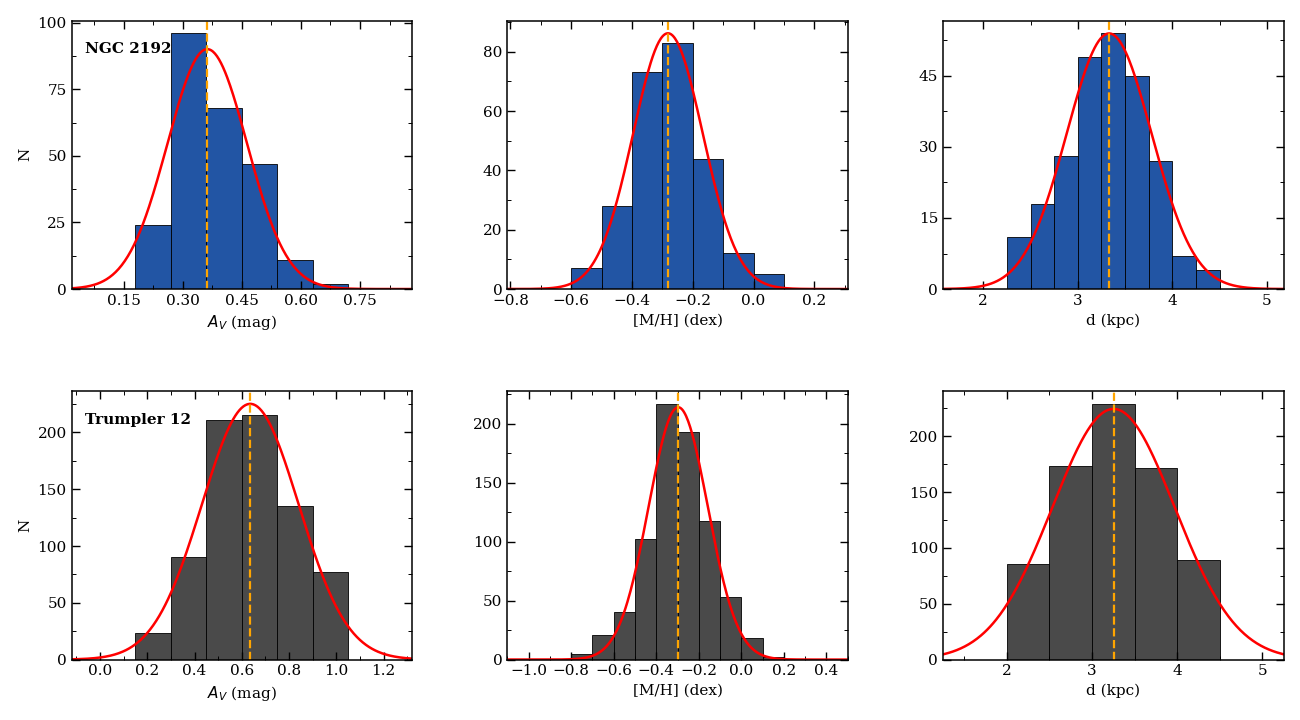}
\caption{Distribution histograms of $V$-band extinction ($A_{\rm V}$), metallicity ([M/H]), and distance ($d$) for individual member stars in NGC~2192 (top row) and Trumpler~12 (bottom row), obtained from the Gaia~DR3 XP spectrophotometric catalog of \citet{Khalatyan2024}. The red solid curves show Gaussian fits to the distributions, while the vertical dashed orange lines indicate the central values and corresponding $1\sigma$ dispersions.}
\label{fig:gaia_xp_histograms}
\end{figure*}

The fundamental parameters derived in this study are broadly consistent with published estimates, although differences among studies may arise from the data, stellar models, and fitting procedures used. For NGC~2192, our estimated age of 1202 Myr and heliocentric distance of 3615 pc are broadly consistent with previous determinations, including the estimates reported by \citet{Cantat-Gaudin20} and \citet{belwal2026time}. However, this agreement does not imply improved precision. The age uncertainty for NGC 2192 is larger than those reported by \citet{park1999ubvi}, \citet{belwal2026time}, and \citet{angelo2025exploring}, although smaller than that reported by \citet{Hunt2023}. For Trumpler 12, our estimated age of 955 Myr is consistent with the literature values within the reported uncertainties, but its uncertainty exceeds those reported by both \citet{angelo2025exploring} and \citet{Hunt2023}. We therefore do not claim a general improvement in age precision over previous studies. Instead, our analysis provides parameter estimates and posterior-based uncertainties for both clusters within a common Bayesian framework. The posterior distributions also illustrate the degeneracies among age, extinction, distance, and metallicity, which should be considered when interpreting the inferred parameters. Figure~\ref{fig:cmd} shows the mean stellar masses corresponding to 1-mag intervals in $G$, based on the mass--luminosity relation of the best-fitting PARSEC isochrone.

\subsection{Cross-Validation with Gaia XP Spectrophotometric Estimates}
\label{subsec:gaia_xp}

To independently validate the fundamental cluster parameters derived from our MCMC-based isochrone fitting, we cross-matched the confirmed member stars of NGC~2192 (248~stars) and Trumpler~12 (749~stars) with the Gaia~DR3 XP spectrophotometric catalog of \citet{Khalatyan2024}. This catalog uses extreme gradient-boosted decision-tree models trained on spectroscopic parameters to derive individual stellar estimates of extinction, metallicity, effective temperature, and surface gravity from Gaia XP spectra. Here, we compare the individual $V$-band extinction ($A_{\rm V}$), metallicity ([M/H]), and distance ($d$) estimates with the corresponding cluster parameters from our MCMC analysis.

The resulting distributions are shown in Figure~\ref{fig:gaia_xp_histograms}. Gaussian fits were applied to the individual stellar distributions to characterize their central values and $1\sigma$ dispersions. For NGC~2192, the XP estimates give $A_{\rm V}=0.36\pm0.11$~mag, [M/H]$=-0.28\pm0.11$~dex, and $d=3333\pm438$~pc. For Trumpler~12, the corresponding values are $A_{\rm V}=0.69\pm0.20$~mag, [M/H]$=-0.30\pm0.14$~dex, and $d=3231\pm480$~pc.

These values are consistent with the MCMC results listed in Table~\ref{tab:parameters}. For NGC~2192, the MCMC metallicity of $Z=0.0088^{+0.0038}_{-0.0035}$ corresponds to [M/H]$\approx-0.25^{+0.14}_{-0.13}$~dex, while $A_{\rm G}=0.31^{+0.09}_{-0.08}$~mag corresponds to $A_{\rm V}\approx0.36$~mag. The MCMC distance of $d=3615^{+70}_{-90}$~pc is also consistent with the XP estimate. For Trumpler~12, the MCMC value of $Z=0.0077^{+0.0017}_{-0.0016}$ corresponds to [M/H]$\approx-0.31^{+0.21}_{-0.25}$~dex, in close agreement with the XP estimate. Similarly, the MCMC distance of $d=2990^{+210}_{-200}$~pc is consistent with the XP value, while $A_{\rm G}=0.49^{+0.13}_{-0.11}$~mag corresponds to an $A_{\rm V}$ range of approximately $0.58$--$0.69$~mag.

The Gaia XP estimates agree well with the MCMC parameters. The differences between the two sets of estimates are within the quoted uncertainties, supporting the consistency of the adopted extinction, metallicity, and distance values for both clusters. The XP results thus provide an independent check of the parameters derived from the CMD fitting.

\subsection{Binary Fraction}\label{sec:binary_fraction}

The binary fraction in OCs provides useful information on their dynamical evolution, internal kinematics, and long-term survival \citep[e.g.][]{vonHippel2002, Sollima2007}. Unresolved binaries can also broaden and distort the observed CMD, which must be considered when studying a cluster's stellar populations \citet{Milone2012}. We estimated the binary fractions of NGC~2192 and Trumpler~12 using the photometric method described by \citet{Milone2012} and \citet{Donada2023}.

\begin{figure*}[t]
    \centering
    \includegraphics[width=\textwidth]{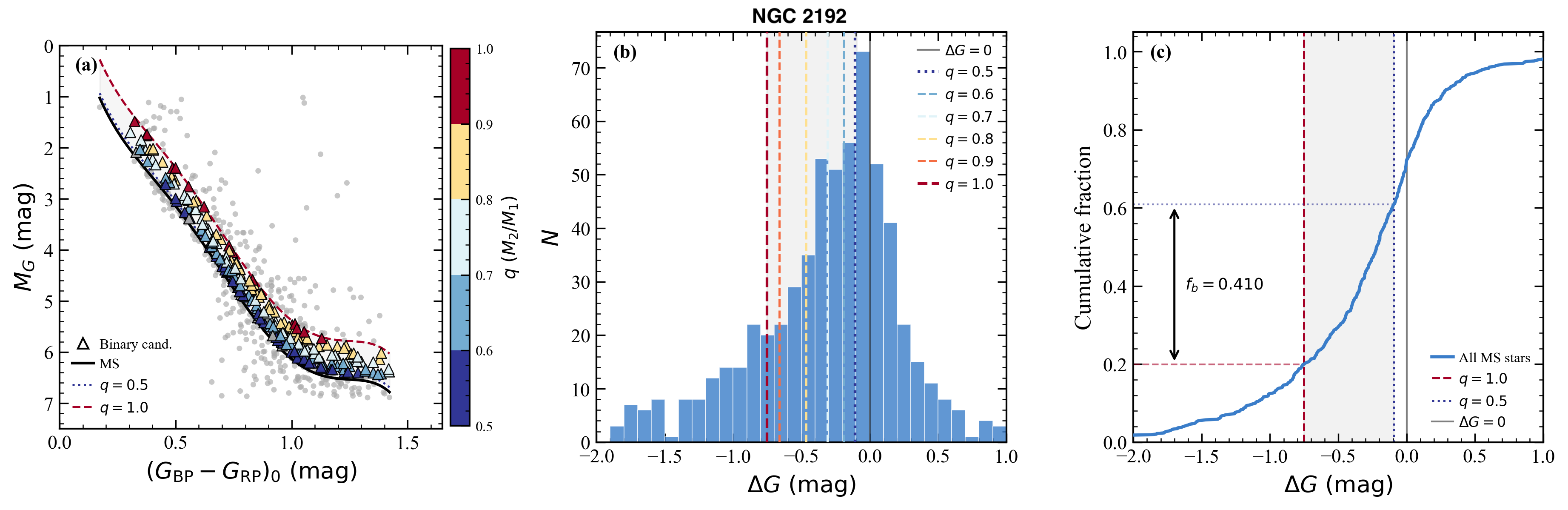}
    \includegraphics[width=\textwidth]{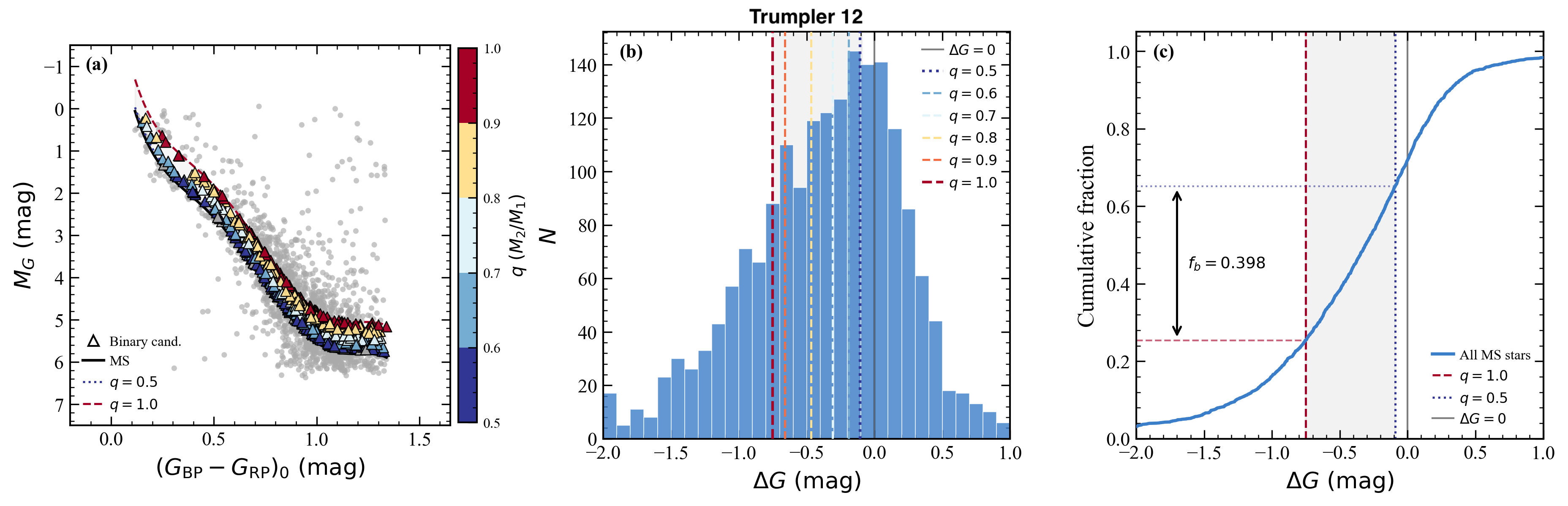}
    \caption{Photometric binary analysis of NGC~2192 and Trumpler~12. The upper panel shows results for NGC~2192, while the lower panel shows results for Trumpler~12. In each case, panel (a) shows the extinction-corrected CMD of the selected MS stars, together with the fitted single-star sequence and the binary selection limits corresponding to $q=0.5$ and $q=1.0$. Panel (b) presents the distribution of $\Delta G$ relative to the fitted MS sequence, and panel (c) shows the corresponding cumulative distribution.}
    \label{fig:binary_fraction}
\end{figure*}

For NGC~2192, the MS sample contains 629 stars after the membership and CMD selection. We determined the single-star sequence by fitting a fifth-degree polynomial to the selected MS locus. We carried out the analysis in the extinction-corrected absolute magnitude plane using the de-reddened $(G_{\rm BP}-G_{\rm RP})_0$ color and absolute $G$ magnitude. We defined the single-star reference sequence by fitting a fifth-degree polynomial to the MS portion of the isochrone adopted for the cluster, restricted to the range used in the binary analysis. We therefore fitted the polynomial to the theoretical isochrone points rather than the observed stars, so potential binaries did not enter the reference-sequence fit. The magnitude of displacement expected for an unresolved binary was calculated from
\begin{equation}
\Delta m = -2.5\log_{10}(1 + q^{\alpha}),
\end{equation}
where $\alpha=3.5$ is the adopted mass--luminosity exponent for MS stars and $q=M_2/M_1$ is the mass ratio \citep{Eker2015, Eker2018}. For $q=0.5$, this relation gives a magnitude offset of approximately $\Delta m=-0.092$ mag. We shifted the reference polynomial towards brighter magnitudes by this amount to define the $q=0.5$ selection boundary. Systems with $0\leq q < 0.5$ were not classified separately because they could not be reliably distinguished from single stars using the adopted photometric criterion. The population outside the high-mass-ratio binary selection, therefore, includes both single stars and unresolved low-mass-ratio binaries. Photometric binary candidates were selected between the $q=0.5$ and $q=1$ boundaries.

The upper part of Figure~\ref{fig:binary_fraction} shows the CMD, the $\Delta G$ distribution, and the cumulative distribution obtained for NGC~2192. Most selected MS stars lie close to the fitted single-star sequence, while some stars are displaced toward brighter magnitudes. This produces an excess at negative $\Delta G$ values, as expected for unresolved binaries \citep{Cinar2026b, Cinar2026c, Cinar2026e}. Of the 629 MS stars, 258 fall within the adopted binary region. This gives a binary fraction of $f_{\rm b}=0.410$, with a 68\% confidence interval of $0.391 \leq f_{\rm b} \leq 0.430$.

For Trumpler~12, we applied the same procedure to the extinction-corrected CMD. The final MS sample contains 1939 stars. We fitted a fifth-degree polynomial to the MS portion of the isochrone adopted for this cluster and used it as the single-star reference sequence. As for NGC 2192, the observed stars were not used in this fit, and binary candidates were selected between the $q=0.5$ and $q=1$ boundaries. The lower part of Figure~\ref{fig:binary_fraction} presents the corresponding CMD, $\Delta G$ distribution, and cumulative distribution. The MS population is concentrated around the fitted single-star sequence, with an extended distribution toward brighter magnitudes. In total, 771 of the 1939 selected MS stars satisfy the binary criterion, resulting in $f_{\rm b}=0.398$. The 68\% confidence interval is $0.387 \leq f_{\rm b} \leq 0.409$.

The estimated binary fraction is slightly higher in NGC~2192 than in Trumpler~12, at $0.410\pm 0.019$ and $0.398\pm 0.011$, respectively. The difference is modest, but both clusters show a substantial population of photometric binary candidates. Since the adopted method mainly identifies systems with mass ratios of $q\geq0.5$, the measured fractions do not represent the full binary populations and should be treated as lower limits. We use these results, along with the clusters' other structural and dynamical properties, in the following discussion.

To examine the effect of the RUWE criterion on the binary fraction estimates, we repeated the analysis including stars with RUWE $>1.4$ and membership probabilities $P_{\rm mem}>0.7$. This added 3 stars to the NGC~2192 sample and 109 stars to the Trumpler~12 sample. The resulting binary fractions were $f_{\rm b}=0.414$ for NGC~2192, with 261 binary candidates, and $f_{\rm b}=0.374$ for Trumpler~12, with 786 binary candidates. For NGC~2192, the binary fraction remains nearly unchanged, increasing from 0.410 to 0.414. For Trumpler~12, it decreases from 0.398 to 0.374. Although the change is more noticeable for Trumpler~12, the overall results remain comparable to those obtained with the adopted RUWE criterion. We therefore retain the original selection criteria and binary fraction estimates for the main analysis.

\section{Kinematic and Orbital Analysis of the Clusters}\label{sec:orbit}

We carried out a dynamical analysis of NGC~2192 and Trumpler~12 to investigate their present-day kinematics and orbital behaviour within the Milky Way. We performed the orbital calculations using the axisymmetric {\sc MWPotential2014} Galactic potential model available in the {\sc galpy} package \citep{Bovy2015}. This model adopts standard Galactic parameters, with the Galactocentric distance of the Sun set to $R_{\rm gc} = 8.2 \pm 0.1$ kpc, the circular velocity at the solar radius to $V_{\rm rot} = 220$ km~s$^{-1}$, and the Sun's vertical offset from the Galactic plane to $z_0 = 25 \pm 5$ pc \citep{Bovy2012}.

The orbit integration used the clusters' six-dimensional phase-space information: equatorial coordinates ($\alpha$, $\delta$), heliocentric distances ($d$), mean proper-motion components ($\mu_\alpha \cos\delta$, $\mu_\delta$), and systemic radial velocities. We adopt cluster distances of 3615 pc for NGC~2192 and 2990 pc for Trumpler~12. We computed the present-day Galactocentric distances ($R_{\rm gc}$) from the heliocentric distances and Galactic coordinates using the standard geometric transformation \citep{Tuncel2019}. The resulting values are $11.74 \pm 0.12$ kpc and 8.03 $\pm$ 0.03 kpc for NGC~2192 and Trumpler~12, respectively.

We integrated the orbits forward in time over intervals corresponding to the estimated cluster ages, namely 1.2 Gyr for NGC~2192 and 0.95 Gyr for Trumpler~12, using a 1 Myr time step. To estimate each cluster's birth radius, we also integrated its orbit backward in time from its present-day Galactic position over a time interval corresponding to the cluster age \citep{Bisht2026b, Bisht2026berkeley}. We adopted the Galactocentric radius reached at the end of this backward integration as the cluster birth radius ($R_{\rm b}$), providing an estimate of its Galactic location at formation \citep{Cinar2025, Elsanhoury2025, Alzhrani2025, Alzhrani2025b}. To propagate the uncertainties in the input parameters, we performed Monte Carlo simulations by generating multiple realizations of the phase-space coordinates within their observational errors and integrating the corresponding orbits. From the resulting trajectories, we derived the apogalactic distance ($R_{\rm a}$), perigalactic distance ($R_{\rm p}$), mean orbital radius ($R_{\rm m}$), eccentricity ($e$), maximum vertical distance from the Galactic plane ($Z_{\rm max}$), orbital period ($P_{\rm orb}$), and birth radius ($R_{\rm b}$). Table~\ref{Tab:dyn_params} lists the derived kinematic and orbital parameters.

\begin{figure*}
\centering
\includegraphics[width=0.4\linewidth]{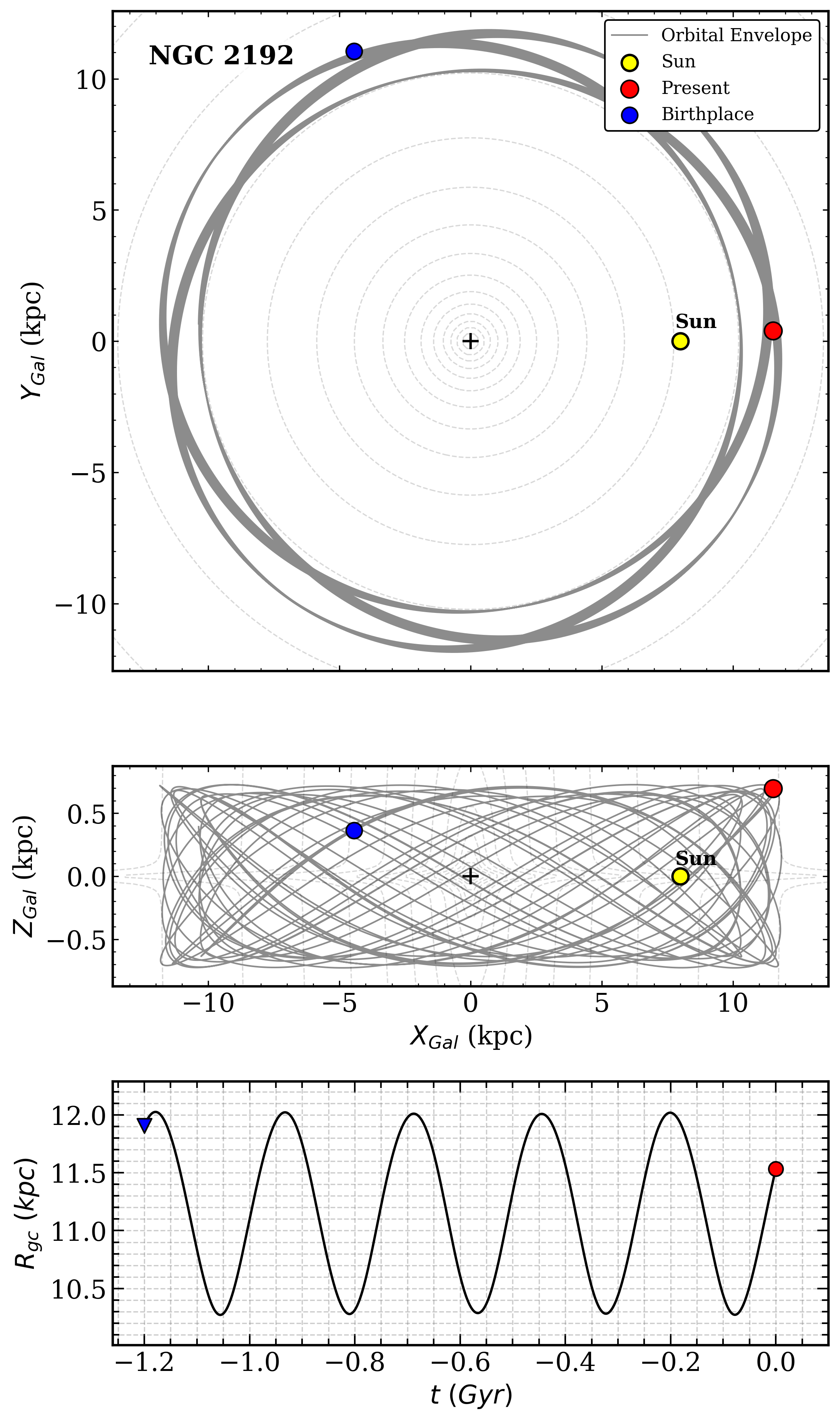}
\includegraphics[width=0.4\linewidth]{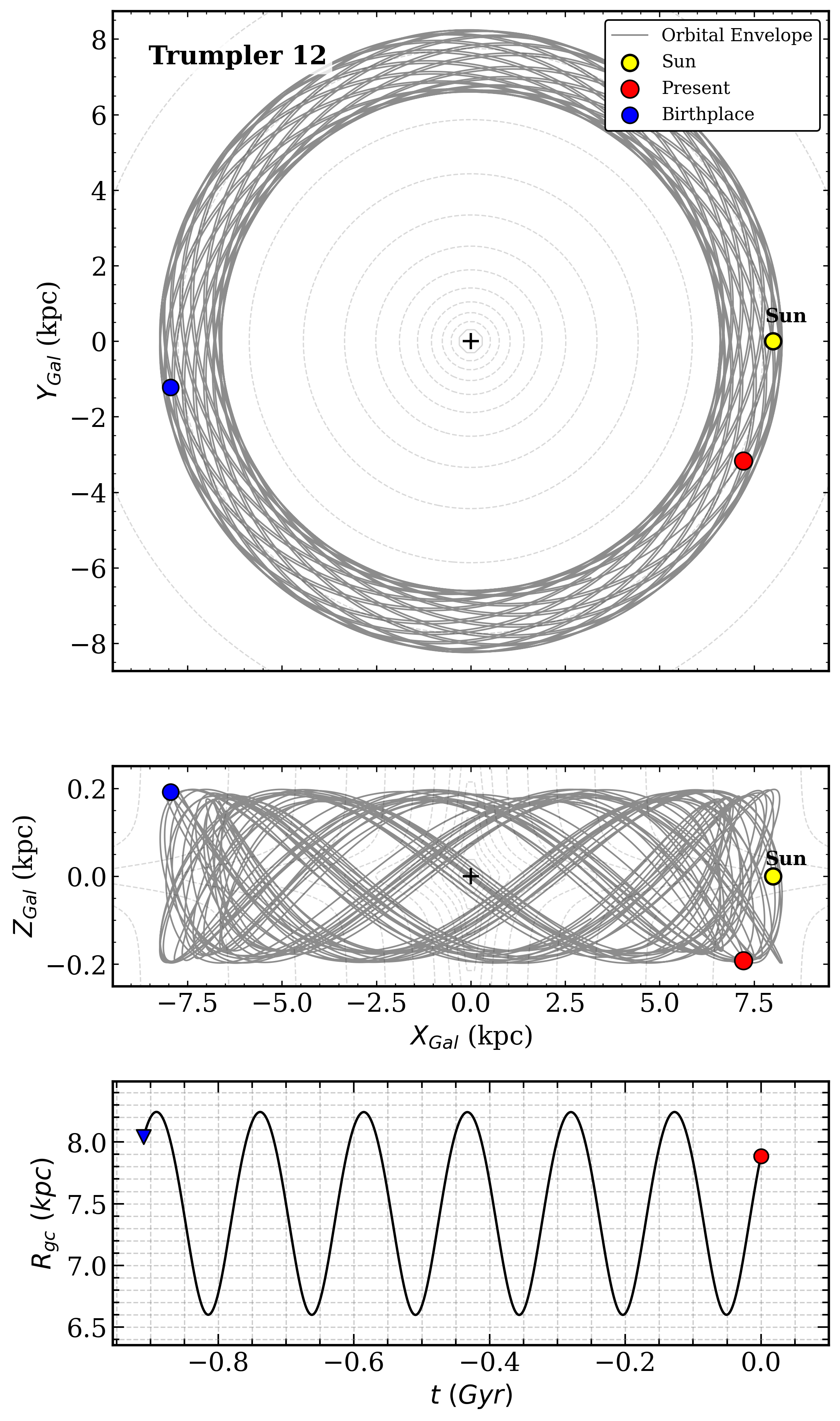}
\caption{Galactic orbits of NGC~2192 (left) and Trumpler~12 (right) integrated using the \texttt{galpy} package with the \texttt{MWPotential2014} Galactic potential. The top panels show the orbital trajectories projected onto the Galactic $X$--$Y$ plane, while the middle panels present the corresponding $X$--$Z$ projections. The bottom panels illustrate the evolution of the Galactocentric distance ($R_{\rm gc}$) over the integration time. The yellow symbol marks the Sun's present position, the red circles indicate the current cluster positions, and the blue circles denote their inferred birth locations.}
\label{fig:orbit}
\end{figure*}

\begin{table}[h]
\centering
\renewcommand{\arraystretch}{1.2}
\setlength{\tabcolsep}{3pt}
\caption{Systemic kinematic and Galactic orbital parameters of NGC~2192 and Trumpler~12. The kinematic quantities include the systemic radial velocity ($V_{\rm R}$) and the Galactic space-velocity components $(U, V, W)$ and total space velocity ($S$), with the space velocities corrected to the LSR. The orbital quantities include the present-day Galactocentric radius ($R_{\rm gc}$), apogalactic and perigalactic radii ($R_{\rm a}$ and $R_{\rm p}$), mean orbital radius ($R_{\rm m}$), guiding radius ($R_{\rm g}$), birth radius ($R_b$), maximum vertical distance ($Z_{\max}$), orbital eccentricity ($e$), and inferred orbital period ($P_{\rm orb}$).}
\label{Tab:dyn_params}
\begin{tabular}{l|cc}
\hline\hline
\textbf{Parameter} & \textbf{NGC~2192} & \textbf{Trumpler~12} \\
\hline
\multicolumn{3}{c}{\textbf{Kinematic Parameters}} \\
\hline
$V_{\rm R}$ (km s$^{-1}$) & 17.48 $\pm$ 1.78 & 24.71 $\pm$ 3.70 \\
$U_{\rm LSR}$ (km s$^{-1}$) & -25.41 $\pm$ 1.60 & -22.69 $\pm$ 11.07 \\
$V_{\rm LSR}$ (km s$^{-1}$) & -7.23 $\pm$ 1.31 & -42.37 $\pm$ 6.98 \\
$W_{\rm LSR}$ (km s$^{-1}$) & -2.19 $\pm$ 1.99 & -1.85 $\pm$ 6.70 \\
$S_{\rm LSR}$ (km s$^{-1}$) & 26.51 $\pm$ 1.58 & 48.10 $\pm$ 8.07\\
\hline
\multicolumn{3}{c}{\textbf{Dynamical Orbital Parameters}} \\
\hline
$R_{\rm gc}$ (kpc)
& $11.74 \pm 0.12$
& 8.03 $\pm$ 0.03 \\
$R_{\rm a}$ (kpc)
& $12.03 \pm 0.39$
& 8.24 $\pm$ 0.14 \\
$R_{\rm p}$ (kpc)
& $10.29 \pm 0.16$
& 6.60 $\pm$ 0.04 \\
$R_{\rm m}$ (kpc)
& $11.16 \pm 0.28$
& 7.42 $\pm$ 0.07 \\
$R_{\rm g}$ (kpc)
& $11.02 \pm 0.25$
& 7.33 $\pm$ 0.03 \\
$R_{\rm b}$ (kpc)
& $11.91 \pm 0.66$
& 8.04 $\pm$ 0.23 \\
$Z_{\rm max}$ (pc)
& $727 \pm 60$
& 198 $\pm$ 27 \\
$e$
& $0.08 \pm 0.01$
& 0.11 $\pm$ 0.01 \\
$P_{\rm orb}$ (Myr)
& $322 \pm 9$
& 206 $\pm$ 2 \\
\hline
\end{tabular}
\end{table}

We determined the systemic radial velocities as weighted means following \citet{Soubiran2018} and \citet{Carrera2022}. For each cluster, we combined the individual radial velocities of the selected probable member stars, using their measurement uncertainties as weights. We obtained each star's radial velocity from the Doppler shifts of identified absorption lines. For NGC~2192, we obtained reliable RV measurements for 14 probable member stars, while Trumpler~12 had 50 probable members, as listed in Appendix~\ref{app:rv}. As described in Appendix~\ref{app:rv}, we used the 12 stars within the $1\sigma$ space-velocity interval for NGC~2192 and the 31 stars within the same interval for Trumpler~12 to determine the systemic radial velocities. The resulting radial velocities are listed in Table~\ref{Tab:dyn_params}. For each cluster, the mean radial velocity was calculated as
\begin{equation}
\langle V_{\rm R} \rangle =
\frac{\sum_i V_{\rm R,i} w_i}{\sum_i w_i},
\end{equation}
where $V_{\rm R,i}$ is the radial velocity of the $i$-th selected member star and $w_i=1/\sigma_{V_{\rm R,i}}^2$ is the corresponding weight, with $\sigma_{V_{\rm R,i}}$ representing the uncertainty of the individual radial-velocity measurement. The internal radial-velocity dispersion was then calculated as
\begin{equation}
\sigma_{V_R} =
\sqrt{
\frac{\sum_i w_i}
{\left(\sum_i w_i\right)^2+\sum_i w_i^2}
\sum_i w_i
\left(V_{\rm R,i}-\langle V_{\rm R}\rangle\right)^2
}.
\end{equation}
We adopted the uncertainty of the mean radial velocity as the maximum of the standard error of the weighted dispersion and the contribution from individual measurement uncertainties. This procedure gives larger weights to radial-velocity measurements with smaller uncertainties, while measurements with larger uncertainties contribute less to the systemic velocity.

We derived the clusters' Galactic space-velocity components using the median Gaia DR3 proper-motion components of the member stars, the isochrone-based cluster distances, and the median systemic radial velocities. The heliocentric $(U, V, W)$ velocity components were calculated with the \texttt{galpy} package \citep{Bovy2015}, adopting the convention in which $U$ is positive toward the Galactic center, $V$ is positive in the direction of Galactic rotation, and $W$ is positive toward the North Galactic Pole. The resulting heliocentric velocities are $(U,V,W)=(-22.89,-29.07,-8.68)$ km s$^{-1}$ for NGC~2192 and $(-117.61,-53.87,-8.34)$ km s$^{-1}$ for Trumpler~12.

To account for the effect of Galactic differential rotation on the in-plane velocity components, we applied corrections to the $U$ and $V$ space-velocity components following the prescription of \citet{Mihalas1981}, but applied no correction to the $W$ space-velocity component. The resulting differential-rotation corrections are $\Delta U=11.02$ and $\Delta V=-8.46$ km s$^{-1}$ for NGC~2192, and $\Delta U=-86.42$ and $\Delta V=1.88$ km s$^{-1}$ for Trumpler~12. The particularly large correction to the $U$ component of Trumpler~12 indicates that a substantial fraction of its initially large negative heliocentric $U$ velocity arises from differential rotation of the Galactic disk rather than from the cluster's peculiar motion. After the differential-rotation correction, we transformed the velocities to the Local Standard of Rest (LSR) using the solar peculiar motion of \citet{Coskunoglu2011}, $(U, V, W)_\odot=(8.50\pm0.29, 13.38\pm0.43,6.49\pm0.26)$ km s$^{-1}$. After applying the differential-rotation corrections and transforming to the Local Standard of Rest (LSR), we obtained $(U,V,W)_{\rm LSR}=(-25.41\pm1.60,-7.23\pm1.31,-2.19\pm1.99)$ km s$^{-1}$ for NGC~2192 and $(-22.69\pm11.07,-42.37\pm6.98,-1.85\pm6.70)$ km s$^{-1}$ for Trumpler~12. Both clusters have similar $U_{\rm LSR}$ and $W_{\rm LSR}$ components, while Trumpler~12 has a more negative $V_{\rm LSR}$, indicating a stronger lag behind local Galactic rotation. We calculated the total LSR-relative space velocity as $S_{\rm LSR}=\sqrt{U_{\rm LSR}^{2}+V_{\rm LSR}^{2}+W_{\rm LSR}^{2}}$, obtaining $26.51\pm1.58$ km s$^{-1}$ for NGC~2192 and $48.10\pm8.07$ km s$^{-1}$ for Trumpler~12. These relatively modest total velocities, together with their individual space-velocity components, are consistent with the kinematic characteristics of the Galactic thin-disk population according to the criteria discussed by \citet{Leggett1992} and \citet{Nissen2004}. The derived heliocentric velocities, differential-rotation corrections, LSR-corrected components, and total space velocities are listed in Table~\ref{Tab:dyn_params}.

The updated orbital parameters for NGC~2192 and Trumpler~12 are listed in Table~\ref{Tab:dyn_params} and shown in Figure~\ref{fig:orbit}. NGC~2192 still follows a low-eccentricity orbit with limited radial excursions and reaches several hundred parsecs above the Galactic plane. Trumpler~12 also follows a low-eccentricity orbit, with its perigalactic radius now estimated at $6.60\pm0.04$ kpc. Its vertical motion remains more limited than that of NGC~2192, keeping it relatively close to the Galactic plane.

The inferred birth radii suggest different formation locations for the two clusters. NGC~2192 has a birth radius of $R_{\rm b}=11.91\pm0.66$ kpc, close to its current location in the outer disk. For Trumpler~12, the updated estimate is $R_{\rm b}=8.04\pm0.23$ kpc, placing its inferred formation location farther out than indicated by the previous estimate. These values come from backward orbit integration in the adopted Galactic potential. The difference between the guiding and birth radii remains larger for NGC~2192, suggesting a larger model-dependent radial displacement. Both estimates depend on the adopted potential and orbit-integration assumptions and should be treated with caution.

\subsection{Model-dependent Radial Displacement}
\label{sec:radial_migration}

\begin{figure*}
    \centering
    \includegraphics[width=0.9\linewidth]{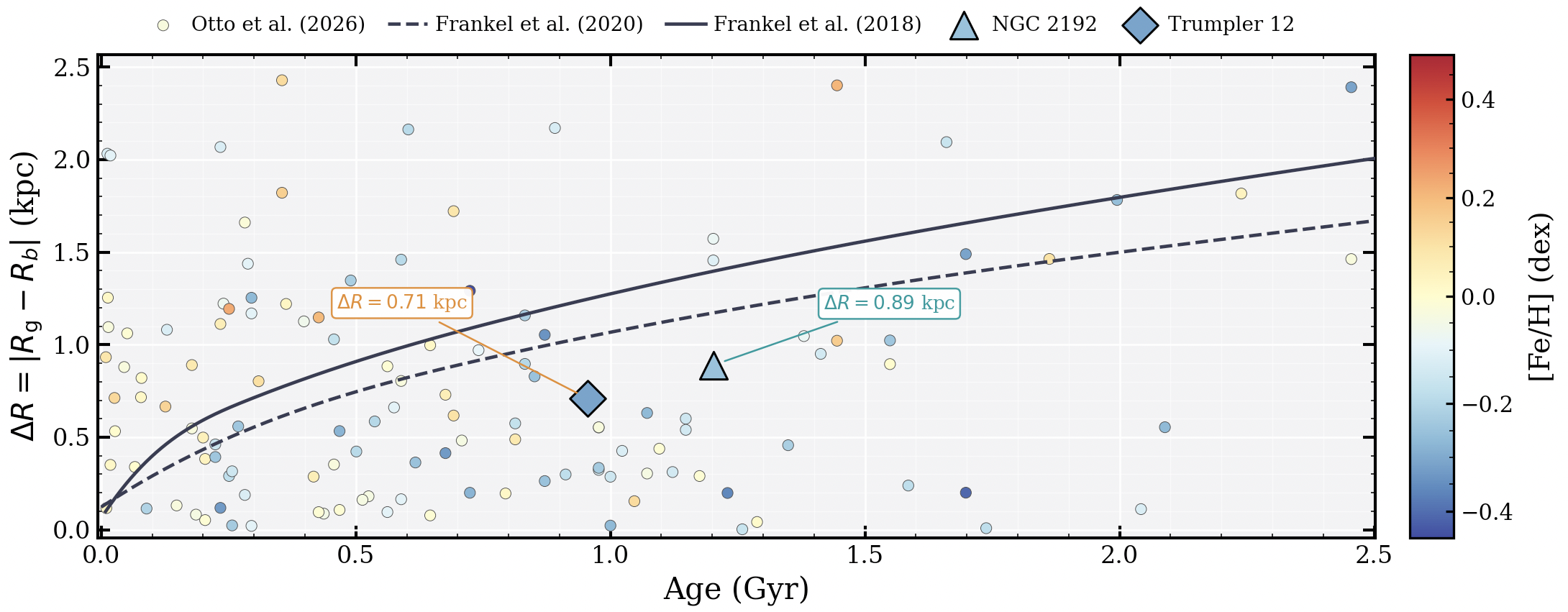}
    \caption{Radial displacement as a function of cluster age. The radial displacement is defined as $\Delta R=|R_{\rm g}-R_{\rm b}|$, where $R_{\rm g}$ is the present-day guiding radius and $R_{\rm b}$ is the estimated birth radius derived from the \texttt{galpy}-based orbital analysis. The color scale represents the cluster metallicity, [Fe/H]. Circles denote the OCs from \citet{Otto2026}, while NGC~2192 and Trumpler~12 are marked by a triangle and a diamond, respectively. The solid and dashed curves represent the relations reported by \citet{Frankel_2018} and \citet{Frankel2020}, respectively.}
    \label{fig:rguide_rgc}
\end{figure*}

We examined the radial displacement of NGC~2192 and Trumpler~12 by comparing their present-day guiding radii with their inferred birth radii. The birth radii were obtained from the \texttt{galpy}-based backward orbital integration described in Section~\ref{sec:orbit}. Here, we define $\Delta R=|R_{\rm g}-R_{\rm b}|$, where $R_{\rm g}$ is the guiding radius and $R_{\rm b}$ is the inferred birth radius. The present-day Galactocentric radius, $R_{\rm gc}$, is a separate quantity and is not used directly to define $\Delta R$. The [Fe/H] values shown in Figure~\ref{fig:rguide_rgc} are those obtained from the isochrone analysis and are included to show the metallicity distribution of the clusters.

For NGC~2192, the difference between $R_{\rm g}$ and $R_{\rm b}$ is $\Delta R=0.89$~kpc, whereas Trumpler~12 has a smaller value of $\Delta R=0.71$~kpc. Thus, within the adopted Galactic potential and orbital model, NGC~2192 shows a slightly larger model-dependent radial displacement than Trumpler~12. Figure~\ref{fig:rguide_rgc} compares the two clusters with the OC sample of \citet{Otto2026}. Both clusters are located in the region mainly occupied by relatively young clusters, and their inferred radial displacements are below the empirical trends reported by \citet{Frankel_2018} and \citet{Frankel2020}. Although the estimated radial displacement is slightly larger for NGC~2192, this difference alone does not establish that it has undergone more significant radial migration than Trumpler~12. The estimated birth radii depend on the adopted Galactic potential and the backward orbital integration, and therefore represent model-dependent quantities. Consequently, the inferred radial displacements may provide insight into the clusters' past Galactic positions, but they do not independently establish distinct formation locations or constitute direct measurements of radial migration.

\section{Investigating the Dynamical Behavior of the Clusters}
\label{sec:lf_mf}
\subsection{Luminosity and Mass Functions of the Clusters}
\label{sec:Luminosity-Mass-Function}

\begin{figure*}[ht!]
\centering
\includegraphics[width=0.7\linewidth]{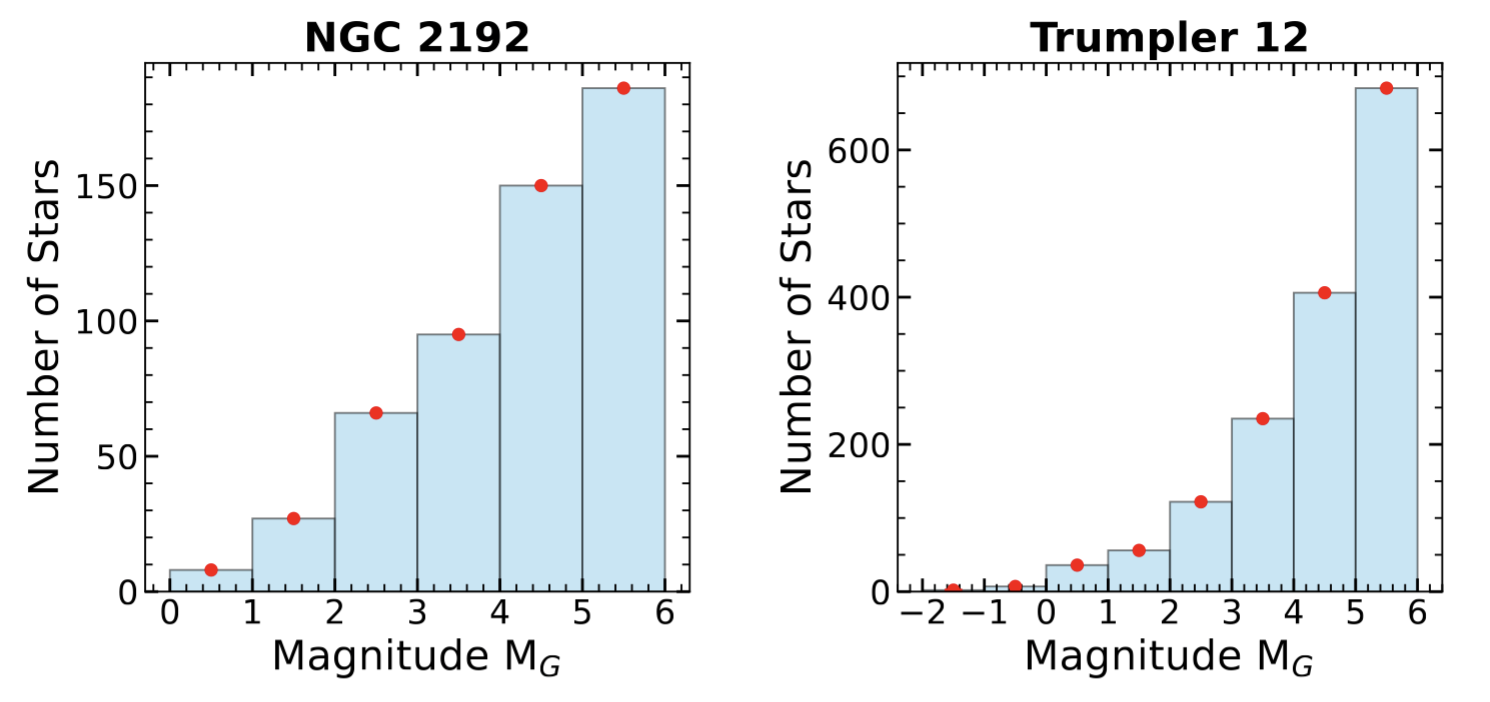}
\caption{Luminosity functions of NGC~2192 and Trumpler~12 constructed using probable cluster members with membership probabilities greater than 70\%. The histograms show the distribution of stars as a function of absolute Gaia magnitude ($M_G$), while the red points with error bars represent the corresponding Poisson uncertainties. Both clusters display an increasing number of stars toward fainter magnitudes, indicating the predominance of low-luminosity stellar populations.}
\label{lf}
\end{figure*}

The luminosity function (LF) describes the distribution of stars by luminosity and forms the basis for deriving the stellar mass function (MF). The LFs of NGC~2192 and Trumpler~12 were constructed using probable cluster members with membership probabilities greater than 70$\%$. The resulting luminosity functions are shown in Figure~\ref{lf}. Both clusters show an increasing number of stars toward fainter magnitudes, indicating that low-luminosity stars dominate their present-day stellar populations. To limit the influence of increasing photometric uncertainties and possible magnitude-dependent incompleteness at faint magnitudes, we restricted the luminosity- and mass-function analyses to probable cluster members with $G \leq 19$ mag and membership probabilities $P_{\rm mem} \geq 70\%$. As discussed in Appendix~\ref{app:phot_compl}, the adopted magnitude limit is a conservative analysis threshold motivated by the degradation of photometric quality toward fainter magnitudes; it is not a direct measurement of catalogue completeness. This restriction reduces the potential influence of faint sources with larger photometric uncertainties on the derived stellar counts.

\begin{figure*}[htb!]
\centering
\includegraphics[width=0.85\linewidth]{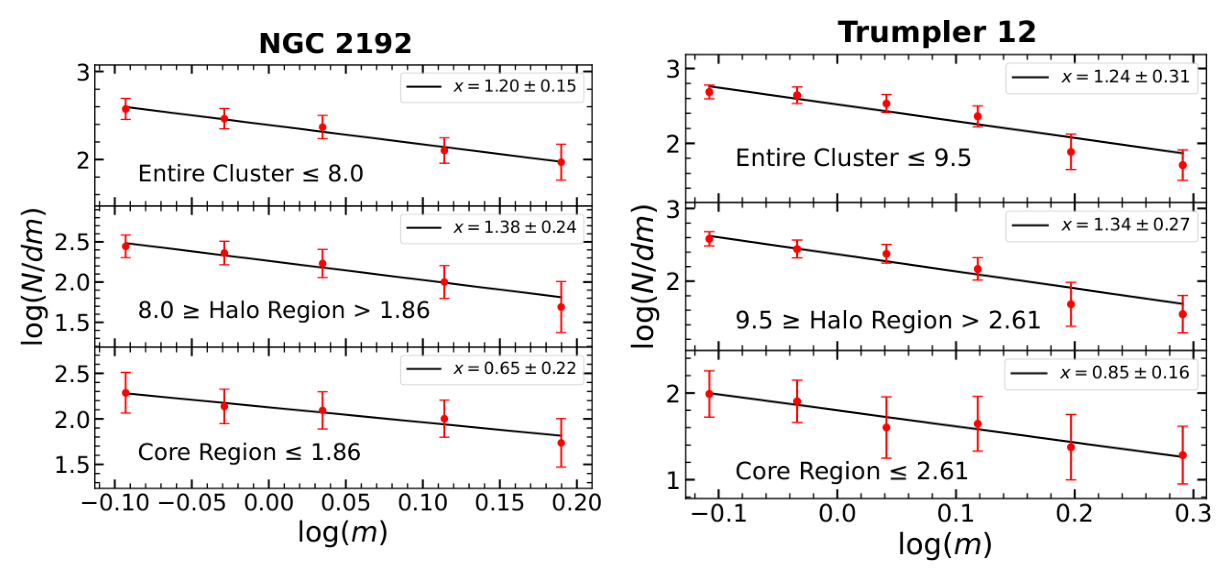}
\caption{Mass functions of NGC~2192 (left) and Trumpler~12 (right) for the entire cluster, halo, and core regions. The red points represent the logarithmic stellar number density in each mass bin, and the solid black lines denote the least-squares fits used to derive the mass-function slopes. The flatter slopes in the core regions and the steeper slopes in the halo regions indicate mass segregation and ongoing dynamical evolution in both clusters.}
\label{fig:MF}
\end{figure*}

We converted the observed luminosity function to a mass distribution using the mass--luminosity relation derived from the best-fitting PARSEC isochrones \citep{marigo2017new}. We grouped the observed stars into magnitude bins and associated each interval with the corresponding stellar mass range from the adopted isochrone. This procedure converted the LF into the MF. Figure~\ref{fig:MF} shows the resulting mass functions. The slope of the MF was determined by fitting a power-law to the mass distribution of cluster members using a least-squares fitting approach, expressed as:
\begin{equation}
\label{eq}
\log \left(\frac{dN}{dM}\right) = -(1+x)\log(M) + \mathrm{constant},
\end{equation}
where $dN$ represents the number of stars within the mass interval $dM$, and $M$ denotes the central mass of the corresponding mass bin. The parameter $x$ is the mass-function slope. Following the structural analysis presented in Section~\ref{sec:stru_para}, the MF slopes were derived separately for the core, halo, and entire cluster regions (Figure~\ref{fig:MF}.

The number of stars used in the mass function and dynamical analyses differs from that obtained in the membership analysis because a magnitude limit of \(G \leq 19\) mag was applied to define the sample used for these calculations. For NGC 2192, the membership analysis identifies 674 stars, of which 463 satisfy the adopted magnitude criterion. Similarly, for Trumpler 12, the membership analysis identifies 2089 stars, of which 1548 satisfy this criterion. We estimated the total stellar mass, mean stellar mass, half-mass radius, and half-mass relaxation time using the corresponding magnitude-limited samples.

To investigate spatial variation in the mass function, we divided each cluster into core, halo, and entire-cluster regions based on the adopted radial boundaries. For NGC 2192, the core region extends from the cluster centre to 1.86 arcmin, while the halo region covers radii from 1.86 to 8.0 arcmin. For Trumpler 12, the core region extends to 2.61 arcmin, and the halo region covers radii from 2.61 to 9.5 arcmin. The entire cluster region encompasses all stars within the adopted cluster radius, namely 8.0 arcmin for NGC 2192 and 9.5 arcmin for Trumpler 12. We calculated the MFs separately for these three regions to investigate how the stellar mass distribution varies with cluster radius.

For NGC~2192, we derived the MF over the stellar mass range $0.77 \leq M/M_{\odot} \leq 1.68$. The resulting MF slopes are $x = 0.65 \pm 0.22$ for the core region, $x = 1.38 \pm 0.24$ for the halo region, and $x = 1.20 \pm 0.15$ for the entire cluster. The total mass of the cluster is estimated to be $508.37 \pm 60~M_{\odot}$, with a mean stellar mass of $1.09 \pm 0.09~M_{\odot}$. The cluster contains 463 probable members with membership probabilities exceeding 70\%.

For Trumpler~12, we derived the MF over the stellar mass range $0.85 \leq M/M_{\odot} \leq 2.19$. The derived MF slopes are $x = 0.85 \pm 0.16$ for the core region, $x = 1.34 \pm 0.27$ for the halo region, and $x = 1.24 \pm 0.31$ for the entire cluster. The total mass of the cluster is estimated to be $2000 \pm 210~M_{\odot}$, with a mean stellar mass of $1.29 \pm 0.12~M_{\odot}$. We identified 1548 probable cluster members in Trumpler~12.

The MF slopes derived for the entire cluster regions are close to the classical Salpeter value of $x=1.35$ \citep{salpeter1955luminosity}, indicating that the present-day MFs over the sampled mass ranges are broadly consistent with a Salpeter-like distribution. However, this does not imply that the clusters have preserved their initial mass functions, as dynamical evolution, unresolved binaries, stellar evolution, and the preferential loss of low-mass stars can affect the present-day MF.

The core regions have flatter MF slopes, while the halo regions show slopes comparable to or slightly steeper than the Salpeter value. This radial variation reflects a larger relative contribution of massive stars in the cluster centres and of lower-mass stars in the outer regions, consistent with mass segregation. The difference between the core and halo slopes is $\Delta x = 0.73 \pm 0.33$ for NGC~2192 and $\Delta x = 0.49 \pm 0.31$ for Trumpler~12, showing a stronger radial variation in NGC~2192. These results suggest that both clusters show evidence of mass-dependent spatial distributions, although the MF slopes alone cannot distinguish dynamical mass segregation from effects related to the initial stellar distribution, unresolved binaries, or stellar evolution. The dynamical significance of these variations is examined further in Section~\ref{sec:relax} using the dynamical evolution parameter.

\begin{figure*}[!ht]
    \centering
    \includegraphics[width=0.85\linewidth]{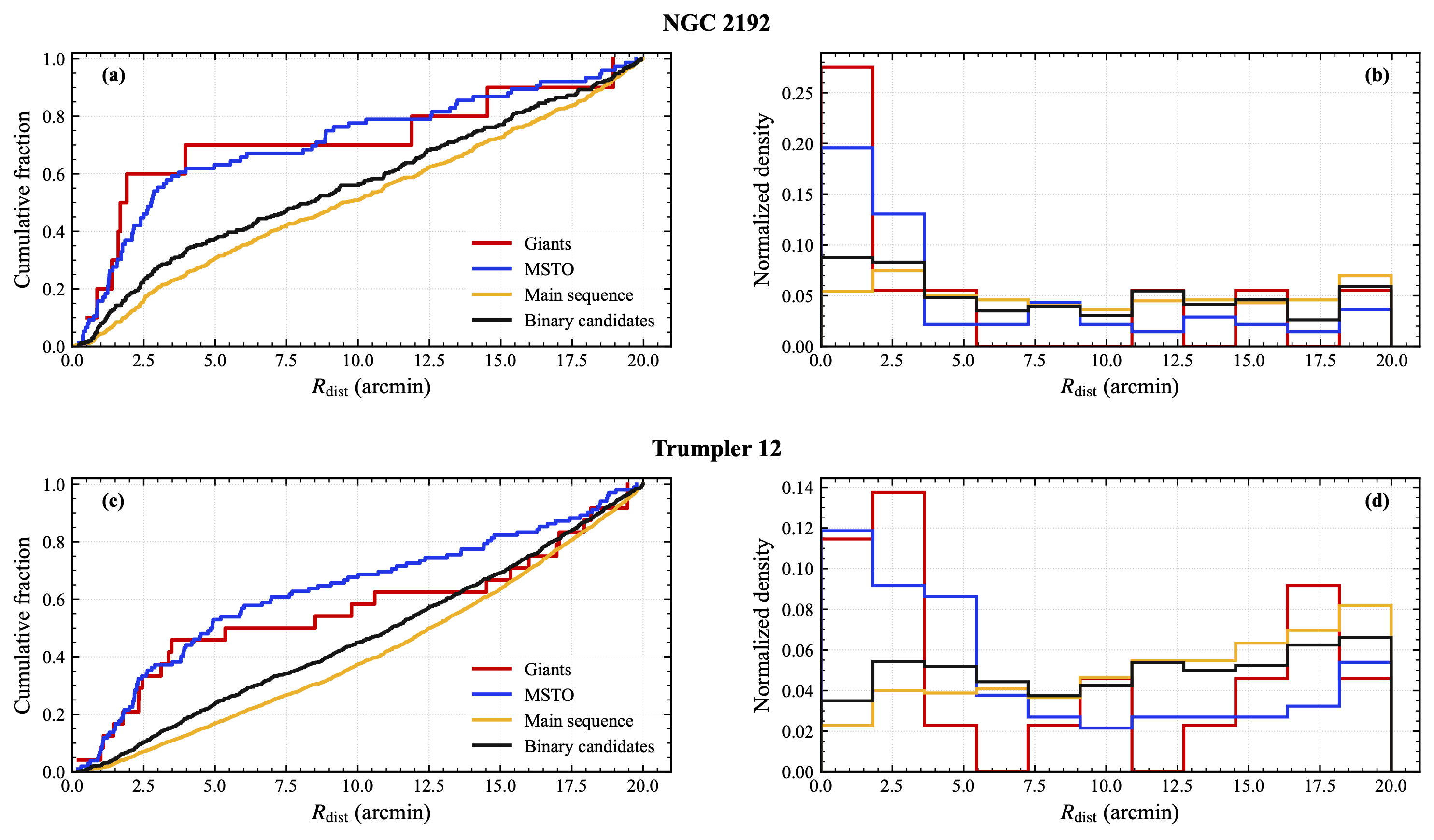}
    \caption{Radial distributions of the stellar populations in NGC~2192 and Trumpler~12. Panels (a) and (c) show the cumulative radial distributions, while panels (b) and (d) show the corresponding normalized radial distributions. We show giants, MSTO stars, main-sequence stars, and photometric binary candidates separately.}
    \label{fig:mass_seg}
\end{figure*}

\subsection{Dynamical State}
\label{sec:relax}

The dynamical evolution of an OC is governed by internal stellar encounters together with its interaction with the Galactic environment. Repeated two-body interactions gradually redistribute kinetic energy among cluster members and provide a characteristic timescale for the system's dynamical evolution \citep{Spitzer1971, Binney2008}. The relaxation time ($T_{\rm relax}$) is therefore a useful parameter for assessing the dynamical state of Galactic OCs. We have previously applied this approach to several OCs investigated using Gaia~DR3 data \citep{Cinar2026a, Cinar2026b, Cinar2026c,   Cinar2026d, Cinar2026e}.

We estimated the relaxation times of Trumpler~12 and NGC~2192 following the formulation of \citet{Spitzer1971}:
\begin{equation}
T_{\rm relax} =
\frac{8.9\times10^5\,\sqrt{N}\,R_{\rm h}^{3/2}}
{\sqrt{\overline{M_{\rm C}}}\,\log(0.4N)},
\end{equation}
where $N$ is the number of cluster members, $\overline{M_{\rm C}}$ is the mean stellar mass in units of $M_{\odot}$, and $R_{\rm h}$ is the half-mass radius in pc. The half-mass radius $R_{\rm h}$ was estimated from the core and tidal radii using the empirical relation of \citet{Sableviciute_2006}:
\begin{equation}
R_{\rm h} =
0.547\times r_{\rm c}
\left(\frac{r_{\rm t}}{r_{\rm c}}\right)^{0.486},
\end{equation}
where $r_{\rm c}$ and $r_{\rm t}$ denote the core and tidal radii, respectively.

For NGC~2192, we considered 463 probable cluster members and adopted a mean stellar mass of $\overline{M_{\rm C}}=1.09~M_{\odot}$. Using the revised structural parameters, $r_{\rm c}=1.86$~arcmin and $r_{\rm t}=16.36$~arcmin, together with the adopted heliocentric distance of 3615~pc, these radii correspond to $r_{\rm c}\simeq1.96$~pc and $r_{\rm t}\simeq17.20$~pc. The resulting half-mass radius is $R_{\rm h}=3.08$~pc, and the corresponding relaxation time is $T_{\rm relax}=43.72$~Myr. The adopted age of NGC~2192, $\log(t/{\rm yr})=9.08$, corresponds to approximately $1.20$~Gyr. Thus, the dynamical age parameter, $\tau={\rm age}/T_{\rm relax}$, is $\tau=27.45$, indicating that the cluster has evolved over many relaxation times.

For Trumpler~12, we considered 1548 probable cluster members and adopted a mean stellar mass of $\overline{M_{\rm C}}=1.29~M_{\odot}$. The revised structural parameters, $r_{\rm c}=2.61$~arcmin and $r_{\rm t}=13.94$~arcmin, correspond to $r_{\rm c}=2.27$~pc and $r_{\rm t}=12.12$~pc at the adopted heliocentric distance of 2990~pc. These values yield a half-mass radius of $R_{\rm h}=2.80$~pc and a relaxation time of $T_{\rm relax}=51.74$~Myr. With an adopted age of $\log(t/{\rm yr})=8.98$, corresponding to approximately $0.95$~Gyr, we obtain $\tau=18.36$. Hence, Trumpler~12 has also evolved over many relaxation times.

The $\tau$ values of both clusters indicate that internal dynamical interactions have had sufficient time to operate throughout their evolutionary histories. In this context, the revised relaxation times provide an important dynamical framework for interpreting the present-day structural and stellar-population properties of Trumpler~12 and NGC~2192. The dynamical ages also allow for a useful quantitative difference to be made between the two systems; NGC~2192 has undergone approximately 27 relaxation times as compared with about 18 for Trumpler~12, which means that the process of internal two-body relaxation in NGC~2192 has had a longer total timescale over which to redistribute the stars' energies and masses. This difference is in agreement with the more pronounced core-to-halo variation in the mass-function slope observed in NGC~2192. Yet the present analysis does not fully separate the effects of internal relaxation from those due to differences in the clusters' initial conditions and their Galactic environments.

\subsection{Radial Mass Segregation}
\label{sec:mass_segregation}

Mass segregation is an important indicator of the dynamical evolution of star clusters. Through two-body relaxation, massive stars tend to become more concentrated toward the cluster centre, while lower-mass stars are preferentially found at larger radii \citep{Spitzer1971, Binney2008, Dib18}. This behaviour has been reported in numerous Galactic OCs and is generally considered a natural consequence of long-term dynamical evolution \citep{Joshi20}. Since both NGC~2192 and Trumpler~12 have evolved over many relaxation times (Section~\ref{sec:relax}), we examined their radial stellar distributions to test for mass segregation.

We divided the probable members into giants, main-sequence turn-off (MSTO) stars, and main-sequence (MS) stars according to their positions in the CMD. The selection boundaries were defined by visually inspecting the CMDs shown in Figure 6. For NGC 2192, giants were selected using $G_{\rm BP}-G_{\rm RP}>0.8$ mag and $G\leq14$ mag, while MSTO and MS stars were selected using $14<G~{\rm (mag)}\leq 16$ and $G > 16$ mag, respectively. For Trumpler 12, giants were identified using $G_{\rm BP}-G_{\rm RP}>1$ mag and $G\leq14$ mag. After excluding these giants, the remaining stars with $13<G~{\rm (mag)}\leq 15$ were assigned to the MSTO group, and those with $G>15$ mag were assigned to the MS group. We treated photometric binary candidates as a separate population and excluded them from these three groups. The corresponding cumulative radial distributions and normalized radial distributions are shown in Figure~\ref{fig:mass_seg}

For NGC~2192, the median radial distances of the giant, MSTO, MS, and binary populations are $1.79$, $2.72$, $9.47$, and $8.31$~arcmin, respectively. The KS tests show significant differences between the giant--MS ($p=9.72\times10^{-3}$), MSTO--MS ($p=1.45\times10^{-9}$), and MSTO--binary ($p=2.23\times10^{-5}$) distributions. For Trumpler~12, the corresponding median values are $9.15$, $3.92$, $12.51$, and $11.17$~arcmin. The MSTO population is significantly more centrally concentrated than the MS and binary populations, with $p<10^{-10}$ for both comparisons. The giant--MS and giant--binary comparisons also show significant differences, whereas the giant--MSTO distributions are statistically consistent ($p=0.091$). The binary-candidate distributions show a weak double-peaked appearance, particularly in the normalized radial distributions. This feature may reflect radial sampling fluctuations or spatial substructure and does not necessarily indicate a separate dynamical population.

The observed radial distributions are consistent with mass segregation in both OCs, with the clearest signature being the more central concentration of the MSTO population relative to the MS population. This behaviour is also consistent with the core-to-halo variation of the mass-function slopes presented in Section~\ref{sec:lf_mf} and with the dynamically evolved state of both clusters. However, the radial trends should not be interpreted as being uniquely caused by dynamical mass segregation. Unresolved binary systems can affect the inferred stellar masses and CMD classification, while stellar evolution can alter the present-day mass distribution, particularly for evolved and turn-off populations. In addition, the observed radial distributions may still depend on the clusters' initial conditions and on uncertainties in membership determination. Therefore, the present results provide evidence consistent with dynamical mass segregation, but these other effects should also be considered when interpreting the observed radial mass distribution.

\begin{table*}[!ht]
\centering
\footnotesize
\caption{Comparison of the fundamental parameters of NGC~2192 and Trumpler~12 with values reported in previous studies.}
\label{tab:cluster_parameters}

\renewcommand{\arraystretch}{0.85}
\setlength{\tabcolsep}{5pt}

\begin{tabular}{l | l | l}
\toprule
\textbf{Parameter} & \textbf{NGC~2192} & \textbf{Trumpler~12} \\
\midrule

\multirow{5}{*}{RA}
& 06:15:18.0 This study 
& 10:06:30.2 This study \\
& 06:15:11.0 \citet{park1999ubvi}
& -- \\
& 06:15:17.0 \citet{angelo2025exploring} 
& 10:06:29.0 \citet{angelo2025exploring} \\

& 06:15:17.39 \citet{Hunt2023}
& 10:06:29.70 \citet{Hunt2023} \\
& 06:15:16.56 \citet{Cantat-Gaudin20}
& 10:06:29.04 \citet{Cantat-Gaudin20} \\

\midrule

\multirow{5}{*}{Dec.}
& +39:49:41.2 This study
& $-$60:16:52.7 This study \\
& +39:51:01.0 \citet{park1999ubvi}
& -- \\
& +39:50:43.0 \citet{angelo2025exploring}
& $-$60:17:31.0 \citet{angelo2025exploring}   \\

& +39:50:33.9 \citet{Hunt2023}
& $-$60:17:40.7 \citet{Hunt2023} \\
& +39:50:45.6 \citet{Cantat-Gaudin20}
& $-$60:17:24.0 \citet{Cantat-Gaudin20} \\

\midrule

\multirow{3}{*}{Parallax (mas)}
& $0.228 \pm 0.067$ This study
& $0.269 \pm 0.070$ This study \\
& 0.2277 \citet{Hunt2023}
& 0.2734 \citet{Hunt2023} \\
& 0.223 \citet{Cantat-Gaudin20}
& 0.253 \citet{Cantat-Gaudin20} \\

\midrule

\multirow{4}{*}{$\mu_{\alpha}\cos\delta$
(mas yr$^{-1}$)}
& $0.188 \pm 0.105$ This study
& $-6.878 \pm 0.358$ This study \\
& $0.18 \pm 0.09$ \citet{angelo2025exploring}
& $-6.89 \pm 0.05$ \citet{angelo2025exploring} \\
& 0.1891 \citet{Hunt2023}
& $-6.890$ \citet{Hunt2023} \\
& 0.193 \citet{Cantat-Gaudin20}
& $-6.913$ \citet{Cantat-Gaudin20} \\

\midrule

\multirow{4}{*}{$\mu_{\delta}$
(mas yr$^{-1}$)}
& $-1.963 \pm 0.144$ This study
& $+4.459 \pm 0.347$ This study \\
& $-1.9689$ \citet{Hunt2023}
& $+4.470$ \citet{Hunt2023} \\
& $-1.962$ \citet{Cantat-Gaudin20}
& $+4.463$ \citet{Cantat-Gaudin20} \\
& $-1.95 \pm 0.04$ \citet{angelo2025exploring}
& $+4.46 \pm 0.06$ \citet{angelo2025exploring} \\

\midrule

\multirow{3}{*}{$E(B-V)$ (mag)}
& $0.12 \pm 0.04$ This study
& $0.22 \pm 0.06$ This study \\
& $0.20 \pm 0.03$ \citet{park1999ubvi}
& -- \\
& $0.22 \pm 0.06$ \citet{angelo2025exploring} 
& $0.20 \pm 0.06$ \citet{angelo2025exploring}  \\

\midrule

\multirow{5}{*}{Distance (kpc)}
& $3.615^{+ 0.070}_{- 0.090}$ This study
& $2.990^{+0.210}_{-0.200}$ This study \\
& $3.50 \pm 0.30$ \citet{park1999ubvi}
& -- \\
& $3.85^{+0.56}_{-0.43}$ \citet{belwal2026time}
& -- \\
& 3.788 \citet{Hunt2023}
& 3.280 \citet{Hunt2023} \\
& 3.589 \citet{Cantat-Gaudin20}
& 3.307 \citet{Cantat-Gaudin20} \\

\midrule

\multirow{6}{*}{Age (Myr)}
& $1202\pm336$ This study
& $955\pm 409$ This study \\
& $1100 \pm 100$ \citet{park1999ubvi}
& -- \\
& $1120 \pm 129$ \citet{belwal2026time}
& -- \\
& $1258.9 \pm 145.3$ \citet{angelo2025exploring}
& $794.3 \pm 184.5$ \citet{angelo2025exploring} \\
& $1066.6 \pm 495.2$ \citet{Hunt2023}
& $863.0 \pm 301.9$ \citet{Hunt2023} \\
& 977.2 \citet{Cantat-Gaudin20}
& 660.7 \citet{Cantat-Gaudin20} \\

\bottomrule
\end{tabular}


\end{table*}
\section{Discussion}
\label{sec:discussion}
The motivation for revisiting NGC 2192 and Trumpler 12 comes from the limited and non-uniform information available for these two clusters. NGC 2192 has been studied through CCD photometry and has also been included in several large cluster catalogues, but its reported fundamental parameters show some variation between studies. Trumpler 12 is less well studied, with much of the available information coming from catalogues and large-scale surveys. In particular, dedicated analyses of its stellar population, structure, and dynamical state have been limited, and its age, distance, and reddening have remained relatively uncertain. These limitations make it difficult to place the two clusters on the same basis when comparing their evolutionary properties. \citep{Tapia2010, Kharchenko2013, Netopil2015, CantatGaudin2020, belwal2026time}

Gaia DR3's availability provides an opportunity to reassess both clusters using the same data set and analysis procedure. Rather than relying on parameters from different catalogues and methods, we selected probable members based on their astrometric properties and used this common sample to examine their photometric, structural, and dynamical properties. The Bayesian MCMC analysis also allows us to include correlations between age, metallicity, extinction, and distance in the parameter estimates, while the Gaia-XP measurements provide an independent check on the derived extinction, metallicity, and distance. The agreement between the two approaches gives a consistent basis for the subsequent comparison of the clusters. \citep{Khalatyan2024}

The main purpose of this analysis is therefore not simply to provide new estimates of basic cluster parameters, but to examine NGC~2192 and Trumpler~12 as two intermediate-age systems with similar ages but different Galactic locations. We combine membership analysis, structural parameters, luminosity and mass functions, photometric binary fractions, relaxation times, and Galactic orbit calculations within the same framework. This allows us to examine whether differences in their present-day stellar distributions relate only to internal dynamical evolution or also to their different Galactic orbital histories. The comparison also includes estimates of their past Galactocentric locations from backward orbital integrations, though these values are model-dependent estimates rather than direct measurements. The inferred radial displacements are 0.89 kpc for NGC~2192 and 0.71 kpc for Trumpler~12, indicating a slightly larger displacement for NGC~2192 within the adopted Galactic potential and orbital model. In this way, the study extends the existing information on both clusters from isolated estimates of their basic parameters to a joint assessment of their present-day structure, stellar populations, and dynamical histories.

\subsection{Comparison with Previous Studies}

The fundamental parameters derived in this work are generally consistent with previous studies of NGC~2192 and Trumpler~12. Some differences remain, which we attribute to different data sets, membership selections, extinction treatments, and parameter-estimation methods. A comparison of the main astrometric and astrophysical parameters is given in Table~\ref{tab:cluster_parameters}. The structural parameters derived for NGC~2192 are consistent with those reported by \citep{belwal2026time}, who already performed a Gaia-based membership analysis and King-profile fitting for this cluster. We do not interpret the re-derived structural parameters as an improvement over that work. Instead, they provide a common reference for comparing NGC~2192 with Trumpler~12 under the same analysis framework. The present study additionally compares the two clusters' binary populations, luminosity and mass functions, radial mass segregation, relaxation times, and Galactic orbital properties. These results broaden the comparison beyond the structural characterization previously presented for NGC~2192.

For NGC~2192, our mean proper motions, $\mu_{\alpha}\cos\delta = 0.188 \pm 0.105$~mas~yr$^{-1}$ and $\mu_{\delta} = -1.963 \pm 0.144$~mas~yr$^{-1}$, are consistent with the Gaia-based values reported by \citet{CantatGaudin2020} and \citet{Hunt2023}. The measured parallax, $\varpi = 0.228 \pm 0.067$~mas, is also consistent with the values of approximately 0.22--0.23~mas reported in these studies.

Our heliocentric distance of $d\simeq 3.62^{+0.07}_{-0.09}$~kpc agrees with previous estimates of $3.50 \pm 0.30$~kpc \citep{park1999ubvi}, $3.85^{+0.56}_{-0.43}$~kpc \citep{belwal2026time}, 3.788~kpc \citep{Hunt2023}, and 3.589~kpc \citep{CantatGaudin2020}. The agreement is good despite the different datasets and methods.

The reddening derived for NGC~2192, $E(B-V)=0.12\pm0.04$~mag, is somewhat lower than the $0.20\pm0.03$~mag reported by \citet{park1999ubvi} and the $0.22\pm0.06$~mag reported by \citet{angelo2025exploring}. This difference may result from different photometric datasets, membership selections, and extinction treatments used in the studies.

Reddening also depends on the age and distance derived from optical CMD fitting. Our age estimate for NGC~2192, $t = 1.20$~Gyr, is broadly consistent with previous results. \citet{park1999ubvi} obtained an age of approximately 1.1~Gyr, while \citet{Tapia2010} derived $\log(t/\mathrm{yr}) \simeq 9.15$, corresponding to approximately 1.4~Gyr. More recent Gaia-based estimates include $1.12 \pm 0.13$~Gyr from \citet{belwal2026time} and approximately 0.98~Gyr from \citet{CantatGaudin2020}. Thus, although the central values differ, the available estimates consistently place NGC~2192 in the intermediate-age regime. Our metallicity, $[\mathrm{Fe/H}] = -0.25^{+0.14}_{-0.13}$~dex, is also consistent with the subsolar metallicity of $[\mathrm{Fe/H}] \simeq -0.31$ dex reported by \citet{Tapia2010}.

For Trumpler~12, our results are similarly consistent with previous Gaia-based studies. The proper motions, $\mu_{\alpha}\cos\delta = -6.878 \pm 0.358$~mas~yr$^{-1}$ and $\mu_{\delta} = 4.459 \pm 0.347$~mas~yr$^{-1}$, closely match the values reported by \citet{CantatGaudin2020} and \citet{Hunt2023}. The derived distance, $d = 2.99^{+0.21}_{-0.20}$~kpc, also agrees with the Gaia-based estimates of 3.28 and 3.31~kpc reported by \citet{Hunt2023} and \citet{CantatGaudin2020}, respectively.

The reddening we obtain, $E(B-V)=0.22\pm0.06$~mag, is consistent with the $E(B-V)=0.20\pm0.06$~mag reported by \citet{angelo2025exploring}. The MCMC age of Trumpler~12, $t = 0.95$~Gyr, is somewhat higher than the $0.66$--$0.86$~Gyr estimates reported by \citet{CantatGaudin2020}, \citet{Hunt2023}, and \citet{angelo2025exploring}. However, these estimates are still within the broad posterior range obtained in this work. The relatively large uncertainty in our age estimate reflects the covariance among age, extinction, distance, and metallicity in optical CMD fitting.

The independent Gaia XP spectrophotometric analysis also supports the metallicity, extinction, and distance estimates obtained from the MCMC analysis. The astrometric parameters of both clusters also agree well with independent Gaia-based studies. Differences in age and reddening remain within the uncertainties associated with the photometric data, membership selection, extinction treatment, and isochrone fitting. The agreement in proper motions and distances supports the adopted cluster memberships and parameter estimates. The Gaia XP results provide an independent check of these estimates and support their use in the subsequent structural, dynamical, and orbital analyses.

We compare the mean radial velocities derived in this study with those reported by \citet{Hunt2023}. For NGC 2192, \citet{Hunt2023} reported a mean radial velocity of (20.754 $\pm$ 5.533) km s$^{-1}$, whereas we obtained (17.48 $\pm$ 1.78) km s$^{-1}$ from 12 stars. For Trumpler 12, their reported value is (24.729 $\pm$ 1.608) km s$^{-1}$, compared with our estimate of (24.71 $\pm$ 3.70) km s$^{-1}$, based on 31 stars. Although our estimated mean radial velocities are slightly lower for the NGC 2192 cluster than those reported by \citet{Hunt2023}, the differences may partly arise from the different numbers of stars used in the respective analyses. Nevertheless, the estimates are consistent within the uncertainties.

\subsection{Dynamical Evolution and Galactic Environment}

Both NGC~2192 and Trumpler~12 have undergone significant dynamical evolution. Although their ages are similar, both clusters have experienced several tens of relaxation times. The radial changes in the mass-function slopes, together with the different spatial distributions of the main-sequence, turn-off, giant, and binary populations, are consistent with mass segregation. Two-body relaxation can gradually change the spatial distribution of stars by mass \citep{Spitzer1971, Binney2008}.

However, the two clusters do not show identical dynamical properties. NGC~2192 has a larger change in the mass-function slope between the core and halo, while Trumpler~12 shows different structural and spatial characteristics. The photometric binary fractions are similar within the uncertainties, although the adopted method is mainly sensitive to systems with relatively high mass ratios and therefore gives a lower limit to the binary fraction. Binary populations can influence both the observed mass function and the dynamical evolution of star clusters \citep{Kroupa2001, Ivanova2005}. These results show that cluster age alone does not fully describe the present dynamical state of the two systems.

Their Galactic orbits also differ. NGC~2192 is located in the outer Galactic disk and reaches a larger maximum distance from the Galactic plane, whereas Trumpler~12 follows an orbit closer to the solar neighbourhood. The estimated birth radii place the two clusters at different Galactocentric distances. Such differences in the Galactic environment can affect cluster evolution through tidal forces, disk and bulge shocks, and encounters with molecular clouds \citep{Lamers2005, Spitzer1971}.

The estimated radial displacement is $\Delta R=0.89$~kpc for NGC~2192 and $\Delta R=0.71$~kpc for Trumpler~12. Although the value is slightly larger for NGC~2192, the difference is modest. Both estimates depend on the adopted Galactic potential and the initial phase-space parameters used in the backward orbital integration \citep{Allen1991, Binney2008}. They should therefore be interpreted as model-dependent estimates of radial displacement, rather than direct measurements of the clusters' past trajectories. The present-day differences between the two clusters likely reflect both internal dynamical evolution and their Galactic orbital histories.

\section{Summary and Conclusion}
\label{sec:conclusion}

We present a comparative study of the OCs NGC~2192 and Trumpler~12 based on Gaia DR3 astrometric and photometric data, Gaia XP spectrophotometry, and available radial-velocity measurements. Although the two OCs have similar intermediate ages, they differ in their Galactic locations and orbital properties, making them suitable for comparing their present-day stellar populations and dynamical states. Our analysis combines probabilistic membership determination, structural analysis, Bayesian MCMC isochrone fitting, Gaia XP cross-validation, photometric binary analysis, luminosity and mass functions, dynamical diagnostics, and Galactic orbit integration. The main results are summarized below:

\begin{enumerate}

\item We identified 674 and 2089 probable members of NGC~2192 and Trumpler~12, respectively, using a membership probability threshold of $P_{\rm mem}\geq70\%$. The Bayesian MCMC analysis yields ages of approximately 1.20 and 0.95~Gyr and heliocentric distances of $3615^{+70}_{-90}$ and $2990^{+210}_{-200}$~pc for NGC~2192 and Trumpler~12, respectively, confirming that both OCs form a useful comparative pair with similar evolutionary ages.

\item We derived the structural parameters of NGC~2192 and Trumpler~12 from Bayesian King-profile fits to their radial density distributions. The core radii are $1.86^{+0.46}_{-0.42}$ and $2.61^{+0.31}_{-0.29}$~arcmin, while the cluster radii are $16.36^{+3.19}_{-2.78}$ and $13.94^{+0.49}_{-0.49}$~arcmin for NGC~2192 and Trumpler~12, respectively. The corresponding concentration parameters are $C=0.94$ and $0.73$, respectively, indicating that NGC~2192 has a larger tidal-to-core radius ratio than Trumpler~12.
 
\item We determined the fundamental astrophysical parameters of NGC~2192 and Trumpler~12 through Bayesian MCMC isochrone fitting. We obtained ages of $\sim1.20$ and $\sim0.95$ Gyr, metallicities of [Fe/H] $=-0.25^{+0.14}_{-0.13}$ and $-0.31^{+0.21}_{-0.25}$ dex. The corresponding $G$-band extinctions are $A_{\rm G}=0.31^{+0.09}_{-0.08}$ and $0.49^{+0.13}_{-0.11}$ mag. These estimates are consistent, within the uncertainties, with the independent Gaia XP-based metallicity, extinction, and distance determinations, supporting the reliability of the adopted cluster parameters.

\item The binary fractions were estimated as $f_{\rm b}=0.410\pm0.019$ for NGC~2192 and $f_{\rm b}=0.398\pm0.011$ for Trumpler~12. Since the adopted method is primarily sensitive to binaries with $q\geq0.5$, these values should be regarded as lower limits on the total binary populations.

\item The orbital analysis shows that NGC~2192 and Trumpler~12 follow relatively low-eccentricity Galactic disk orbits, with $e=0.08\pm0.01$ and 0.11$\pm$0.01, respectively. NGC~2192 occupies the outer Galactic disk, with a mean orbital radius of $R_{\rm m}=11.16\pm0.28$~kpc and a maximum vertical excursion of $Z_{\rm max}=727\pm60$~pc, whereas Trumpler~12 follows a more radially extended orbit around the solar neighbourhood, with $R_{\rm m}=7.42\pm0.07$~kpc and $Z_{\rm max}=198\pm27$~pc. Their inferred birth radii of $11.91\pm0.66$ and 8.04$\pm$0.23 kpc, respectively, indicate distinctly different formation locations within the Galactic disk. The LSR-corrected space velocities differ mainly in the $V$ component, which is more negative for Trumpler~12 (-42.37$\pm$6.98 km~s$^{-1}$) than for NGC~2192 (-7.23$\pm$1.31 km~s$^{-1}$), while their $U$ and $W$ components are consistent within the uncertainties.

\item We investigated the dynamical states of NGC~2192 and Trumpler~12 through their relaxation times. The revised half-mass radii are $3.08$ and $2.80$~pc, yielding $T_{\rm relax}=43.72$ and $51.74$~Myr for NGC~2192 and Trumpler~12, respectively. Considering their adopted ages of $t$=1202 and 955 Myr, the corresponding dynamical age parameters are $\tau\simeq27$ and 18. Thus, both clusters have evolved over many relaxation times, indicating that internal dynamical interactions have had sufficient time to influence their long-term evolution.
 
\item The backward orbit integrations estimate the past Galactocentric locations of the two clusters within the adopted Galactic model. The absolute offsets between the present-day guiding radii and these model-dependent past radii are $\Delta R=0.89$~kpc for NGC~2192 and $\Delta R=0.71$~kpc for Trumpler~12. NGC~2192, therefore, has a slightly larger offset between these two radius estimates. However, this comparison does not distinguish changes in guiding radius from radial orbital oscillations. These offsets depend on the adopted Galactic potential, the input cluster parameters, and the backward integration time, and should not be interpreted as direct measurements of the clusters' past trajectories or as definitive evidence of distinct formation locations.
\end{enumerate}

\newpage
\begin{acknowledgments}
The authors thank the anonymous referee for their constructive comments and suggestions, which helped improve the manuscript. Ing-Guey Jiang acknowledges support from the National Science and Technology Council (NSTC), Taiwan, under grants NSTC 113-2112-M-007-030 and NSTC 114-2112-M-007-029. Alok Durgapal gratefully acknowledges the Department of Physics, D.S.B. Campus, Kumaun University, Nainital, for its valuable support and encouragement throughout this research. This research was supported by doctoral scholarships awarded to Deniz Cennet Çınar and Seval Taşdemir by the Scientific and Technological Research Council of Türkiye (TÜBİTAK) through the BİDEB 2211 – National PhD Scholarship Programs. This research used NASA's Astrophysics Data System. The VizieR and SIMBAD databases at CDS, Strasbourg, France, were invaluable for the project, as were data from the European Space Agency (ESA) mission \emph{Gaia}\footnote{https://www.cosmos.esa.int/gaia}, processed by the \emph{Gaia} Data Processing and Analysis Consortium (DPAC)\footnote{https://www.cosmos.esa.int/web/gaia/dpac/consortium}. National institutions have funded DPAC, particularly those participating in the \emph{Gaia} Multilateral Agreement.

\end{acknowledgments}

\facilities{Gaia}

\appendix

\section{ Photometric quality and adopted magnitude limits}\label{app:phot_compl}

We examined the magnitude dependence of the Gaia DR3 photometric uncertainties to assess the photometric quality of the adopted sample. Table~\ref{tab:photometric_errors} summarizes the corresponding uncertainties as a function of $G$ magnitude. At bright magnitudes ($G \leq 17$~mag), the uncertainties remain low and nearly constant, with $\sigma_{\rm G} \sim 0.003$~mag and colour uncertainties below $\sim 0.01$~mag. The uncertainties gradually increase toward fainter magnitudes. In the $G=18$--19~mag range, the colour uncertainties reach $\sim 0.04$~mag, followed by a more pronounced increase beyond $G \approx 19$~mag. At $G=20$--21~mag, the colour uncertainties reach $\sim 0.22$--0.23~mag. For stars fainter than $G \approx 21$~mag, the uncertainties increase sharply, indicating a substantial degradation in photometric quality.

The magnitude dependence of the photometric uncertainties diagnoses measurement quality but does not directly quantify catalogue completeness. To assess the approximate photometric completeness limit of sources in both OC fields, we examined star counts in the $G$-magnitude intervals listed in Table~\ref{tab:photometric_errors}. In both fields, the counts peak in the $G=20.0-20.5$ mag interval, then decline slightly at fainter magnitudes and decrease sharply at $G\geq 21$ mag. Based on this distribution, we adopted $G = 20.5$ mag as the approximate completeness limit for the fields under study. However, we applied a brighter limit in the analyses to select a sample with smaller photometric uncertainties. Compared with the 20.0--20.5 mag interval, the mean $G$-magnitude uncertainties in the 19.5--20.0 mag interval are 26.5\% and 29.3\% lower for NGC 2192 and Trumpler 12, respectively, while the mean color uncertainties are 35.6\% and 40.1\% lower. We therefore restricted the analyses of both clusters to sources with $G\leq 20$ mag, particularly to reduce the contribution of color uncertainties to the scatter in the CMDs. For the luminosity- and mass-function analyses, we adopted the brighter limit of $G \leq 19$~mag to reduce the potential effects of increasing photometric uncertainties and magnitude-dependent incompleteness on the derived stellar counts. Thus, the approximate turnover magnitude at $G=20.5$ mag provides an empirical indication of where incompleteness may become increasingly important, while $G\leq20$ mag defines the photometric quality limit adopted for the initial sample and $G\leq 19$ mag provides a more conservative limit for the luminosity- and mass-function analyses. These limits should not be interpreted as quantitatively measured completeness thresholds, since no independent completeness test was performed.

\begin{table*}
\centering
\small
\renewcommand{\arraystretch}{0.90}
\caption{Mean Gaia DR3 photometric uncertainties for stars in the fields of
NGC~2192 and Trumpler~12 as a function of apparent $G$ magnitude. For each
magnitude interval, $N$ is the number of stars, while $\sigma_{\rm G}$ and
$\sigma_{G_{\rm BP}-G_{\rm RP}}$ denote the mean uncertainties in the
$G$ magnitude and $(G_{\rm BP}-G_{\rm RP})$ color, respectively.}
\label{tab:photometric_errors}
\begin{tabular}{c|ccc|ccc}
\toprule
 & \multicolumn{3}{c|}{\textbf{NGC 2192}} & \multicolumn{3}{c}{\textbf{Trumpler 12}} \\\cmidrule(lr){2-4} \cmidrule(lr){5-7}$G$ (mag) & $N$ & $\sigma_{{\rm G}}$ & $\sigma_{{G_{{\rm BP}}-G_{{\rm RP}}}}$ & $N$ & $\sigma_{{\rm G}}$ & $\sigma_{{G_{{\rm BP}}-G_{{\rm RP}}}}$ \\ \hline \hline
6--14 & 221 & 0.0028 & 0.0053 & 1031 & 0.0030 & 0.0069 \\ 
14--15 & 246 & 0.0029 & 0.0053 & 1283 & 0.0029 & 0.0063 \\ 
15--16 & 500 & 0.0029 & 0.0060 & 2638 & 0.0029 & 0.0065 \\ 
16--17 & 851 & 0.0029 & 0.0094 & 5134 & 0.0029 & 0.0097 \\ 
17--18 & 1346 & 0.0030 & 0.0182 & 9627 & 0.0031 & 0.0166 \\ 
18--19 & 1691 & 0.0035 & 0.0412 & 17115 & 0.0035 & 0.0354 \\ 
19.0--19.5 & 986 & 0.0041 & 0.0703 & 12044 & 0.0043 & 0.0600 \\ 
19.5--20.0 & 1076 & 0.0050 & 0.1029 & 13997 & 0.0053 & 0.0943 \\ 
20.0--20.5 & 1368 & 0.0068 & 0.1598 & 15562 & 0.0075 & 0.1575 \\ 
20.5--21.0 & 1294 & 0.0130 & 0.2755 & 15175 & 0.0141 & 0.2897 \\ 
21.0--21.5 & 204 & 0.0246 & 0.4425 & 1423 & 0.0266 & 0.4509 \\ 
21.5--22.0 & 10 & 0.0452 & 0.1962 & 2 & 0.0475 & 0.4980 \\ \hline
Total/Error & 9793 & 0.0058 & 0.0984 & 95031 & 0.0065 & 0.1092 \\ \hline
\bottomrule
\end{tabular}
\end{table*}

\section{Radial Velocity Measurements}\label{app:rv}

To investigate the spread in radial velocities among the astrometrically selected members of NGC~2192 and Trumpler~12, we combined the radial and tangential velocity components to examine the space-velocity distributions and assess their effect on the mean cluster radial velocities. For each star, we calculated the tangential velocity as $V_{\rm T} = (4.74047/\varpi)\sqrt{\mu_{\alpha *}^{2}+\mu_{\delta}^{2}}$, where $\varpi$ is the parallax in milliarcseconds (mas), and $\mu_{\alpha *}$ and $\mu_{\delta}$ are the proper-motion components in mas yr$^{-1}$. We then calculated the space velocity as $S_{\rm Vel}=\sqrt{V_{\rm T}^{2}+V_{\rm R}^{2}}$, where $V_{\rm R}$ is the measured radial velocity. No correction for the Local Standard of Rest (LSR) was applied, as our aim was to examine the velocity distributions rather than determine the cluster motions relative to the LSR.

We calculated the mean radial velocities using stars within the $1\sigma$, $2\sigma$, and $3\sigma$ intervals of each space-velocity distribution. For NGC~2192, the $1\sigma$ sample contained 12 stars and yielded a mean radial velocity of $17.48 \pm 1.78$ km s$^{-1}$. The corresponding values for the $2\sigma$ and $3\sigma$ samples were $17.40 \pm 1.77$ km s$^{-1}$ (13 stars) and $17.59 \pm 1.85$ km s$^{-1}$ (14 stars), respectively. For Trumpler~12, the $1\sigma$ sample contained 31 stars and yielded $24.71 \pm 3.70$ km s$^{-1}$, while the $2\sigma$ and $3\sigma$ samples gave $29.72 \pm 3.45$ km s$^{-1}$ (48 stars) and $29.73 \pm 3.35$ km s$^{-1}$ (50 stars), respectively.

For NGC~2192, the mean radial velocity remains consistent across all three selections. In Trumpler~12, however, the mean increases by approximately $5$ km s$^{-1}$ when the selection is extended from $1\sigma$ to $2\sigma$, with little further change between the $2\sigma$ and $3\sigma$ samples. This difference indicates that stars farther from the mean space velocity noticeably affect the estimated mean radial velocity of Trumpler~12. We therefore adopted the mean radial velocity derived from the $1\sigma$ sample for our subsequent analysis. We retained stars in the $2\sigma$ and $3\sigma$ intervals in the membership lists because astrometric analysis established their membership independently; we used space-velocity selection only to determine mean radial velocities, which did not alter the astrometric membership classification. Tables~\ref{tab:RV_NGC2192} and \ref{tab:RV_Tr12} present the results for all three selections.


\begin{table*}
\centering
\small
\caption{Radial, tangential, and space velocities for NGC 2192.}\label{tab:RV_NGC2192}
\begin{tabular}{ccccccrrrc}
\hline
Order & $\alpha$ (J2000) & $\delta$ (J2000) & $G$ (mag) & $P_{\rm mem}$ & RUWE & $V_{\rm T}$ (km\,s$^{-1}$) & $V_{\rm R}$ (km\,s$^{-1}$) & $S_{\rm Vel}$ (km\,s$^{-1}$) & $\sigma$ Group \\
\hline
1 & 06:15:00.02 & +39:48:16.5 & 13.78 & 0.99 & 0.97 & $32.23 \pm 2.09$ & $15.13 \pm 3.45$ & $35.60 \pm 2.40$ & 1$\sigma$ \\
2 & 06:15:16.38 & +39:52:02.2 & 13.77 & 0.83 & 1.31 & $32.31 \pm 3.25$ & $16.83 \pm 3.37$ & $36.43 \pm 3.28$ & 1$\sigma$ \\
3 & 06:15:20.92 & +39:50:49.9 & 13.90 & 0.98 & 1.02 & $36.22 \pm 2.89$ & $12.64 \pm 2.65$ & $38.36 \pm 2.87$ & 1$\sigma$ \\
4 & 06:15:14.69 & +40:09:34.8 & 13.58 & 0.90 & 1.02 & $38.15 \pm 2.68$ & $8.35 \pm 2.51$ & $39.05 \pm 2.68$ & 1$\sigma$ \\
5 & 06:15:18.99 & +39:52:18.6 & 14.39 & 0.99 & 0.97 & $41.38 \pm 4.08$ & $9.28 \pm 5.68$ & $42.41 \pm 4.17$ & 1$\sigma$ \\
6 & 06:15:08.61 & +39:49:29.5 & 14.22 & 0.96 & 1.19 & $39.75 \pm 4.95$ & $15.89 \pm 6.87$ & $42.81 \pm 5.26$ & 1$\sigma$ \\
7 & 06:15:16.16 & +39:48:58.3 & 13.92 & 0.97 & 0.96 & $41.25 \pm 3.43$ & $12.81 \pm 3.49$ & $43.20 \pm 3.44$ & 1$\sigma$ \\
8 & 06:15:27.68 & +39:52:17.0 & 14.39 & 0.99 & 1.02 & $38.71 \pm 3.64$ & $22.01 \pm 32.31$ & $44.53 \pm 16.28$ & 1$\sigma$ \\
9 & 06:15:09.59 & +39:49:44.3 & 14.12 & 0.99 & 1.05 & $45.48 \pm 4.58$ & $11.54 \pm 3.17$ & $46.92 \pm 4.51$ & 1$\sigma$ \\
10 & 06:14:02.11 & +39:53:22.7 & 13.22 & 0.97 & 1.04 & $46.80 \pm 3.60$ & $9.09 \pm 1.76$ & $47.67 \pm 3.55$ & 1$\sigma$ \\
11 & 06:16:18.23 & +39:51:33.9 & 13.29 & 0.95 & 1.03 & $45.52 \pm 3.63$ & $24.71 \pm 1.10$ & $51.79 \pm 3.23$ & 1$\sigma$ \\
12 & 06:15:13.76 & +39:50:38.0 & 13.45 & 0.99 & 1.20 & $47.84 \pm 4.57$ & $21.17 \pm 3.08$ & $52.31 \pm 4.36$ & 1$\sigma$ \\
13 & 06:15:20.63 & +39:42:11.6 & 14.31 & 0.85 & 1.05 & $26.44 \pm 1.72$ & $-19.30 \pm 15.03$ & $32.73 \pm 8.97$ & 2$\sigma$ \\
14 & 06:15:10.67 & +39:51:31.0 & 14.53 & 0.99 & 1.10 & $38.59 \pm 4.40$ & $66.31 \pm 11.46$ & $76.72 \pm 10.15$ & $3\sigma$ \\
\hline
\hline
\end{tabular}
\end{table*}

\begin{table*}
\centering
\small
\caption{Radial, tangential, and space velocities for Trumpler 12.}\label{tab:RV_Tr12}
\begin{tabular}{ccccccrrrc}
\hline
Order & $\alpha$ (J2000) & $\delta$ (J2000) & $G$ (mag) & $P_{\rm mem}$ & RUWE & $V_{\rm T}$ (km\,s$^{-1}$) & $V_{\rm R}$ (km\,s$^{-1}$) & $S_{\rm Vel}$ (km\,s$^{-1}$) & $\sigma$ Group \\
\hline
1 & 10:05:40.48 & -60:31:30.9 & 12.76 & 0.94 & 0.95 & $100.21 \pm 2.65$ & $-19.70 \pm 0.79$ & $102.13 \pm 2.60$ & 1$\sigma$ \\
2 & 10:07:41.56 & -60:08:57.8 & 14.48 & 0.98 & 0.97 & $102.60 \pm 4.34$ & $9.63 \pm 13.16$ & $103.05 \pm 4.50$ & 1$\sigma$ \\
3 & 10:06:05.31 & -60:02:55.6 & 14.93 & 0.95 & 0.93 & $118.14 \pm 6.99$ & $-7.47 \pm 5.85$ & $118.38 \pm 6.99$ & 1$\sigma$ \\
4 & 10:07:58.20 & -60:28:50.7 & 13.14 & 0.88 & 0.97 & $112.93 \pm 3.45$ & $43.45 \pm 0.61$ & $121.00 \pm 3.23$ & 1$\sigma$ \\
5 & 10:06:29.92 & -60:17:24.7 & 13.72 & 0.99 & 1.17 & $119.59 \pm 5.19$ & $19.26 \pm 2.05$ & $121.13 \pm 5.13$ & 1$\sigma$ \\
6 & 10:05:26.36 & -60:14:14.4 & 14.09 & 0.90 & 1.04 & $82.99 \pm 2.56$ & $-100.27 \pm 22.13$ & $130.16 \pm 17.13$ & 1$\sigma$ \\
7 & 10:06:32.91 & -60:15:05.1 & 13.32 & 0.99 & 1.18 & $129.45 \pm 5.06$ & $25.15 \pm 1.97$ & $131.87 \pm 4.98$ & 1$\sigma$ \\
8 & 10:06:21.03 & -60:16:25.4 & 13.70 & 0.99 & 0.96 & $128.92 \pm 5.26$ & $30.28 \pm 14.80$ & $132.43 \pm 6.14$ & 1$\sigma$ \\
9 & 10:06:53.28 & -60:18:55.7 & 13.21 & 0.99 & 0.93 & $134.81 \pm 5.07$ & $22.34 \pm 1.38$ & $136.65 \pm 5.01$ & 1$\sigma$ \\
10 & 10:06:18.00 & -60:18:33.9 & 12.83 & 0.99 & 1.02 & $136.09 \pm 5.63$ & $20.89 \pm 0.92$ & $137.69 \pm 5.56$ & 1$\sigma$ \\
11 & 10:06:32.86 & -60:18:09.0 & 12.55 & 0.99 & 0.91 & $135.39 \pm 4.71$ & $41.03 \pm 15.44$ & $141.47 \pm 6.35$ & 1$\sigma$ \\
12 & 10:06:29.84 & -60:16:15.6 & 13.56 & 0.99 & 1.02 & $139.89 \pm 5.87$ & $23.18 \pm 2.97$ & $141.80 \pm 5.81$ & 1$\sigma$ \\
13 & 10:06:46.14 & -60:12:27.3 & 12.62 & 0.88 & 1.07 & $137.56 \pm 5.62$ & $40.70 \pm 0.52$ & $143.46 \pm 5.39$ & 1$\sigma$ \\
14 & 10:05:01.39 & -60:27:09.4 & 14.31 & 0.96 & 0.94 & $146.27 \pm 7.77$ & $11.37 \pm 2.43$ & $146.71 \pm 7.75$ & 1$\sigma$ \\
15 & 10:06:37.37 & -60:18:14.4 & 13.82 & 0.99 & 0.97 & $145.92 \pm 6.91$ & $21.50 \pm 6.35$ & $147.50 \pm 6.90$ & 1$\sigma$ \\
16 & 10:08:44.88 & -60:19:34.8 & 11.75 & 0.99 & 1.02 & $147.12 \pm 9.01$ & $26.68 \pm 2.23$ & $149.52 \pm 8.87$ & 1$\sigma$ \\
17 & 10:06:47.63 & -60:19:42.8 & 13.26 & 0.99 & 1.04 & $148.44 \pm 5.92$ & $22.09 \pm 1.83$ & $150.08 \pm 5.86$ & 1$\sigma$ \\
18 & 10:06:42.43 & -60:18:52.6 & 13.38 & 0.99 & 0.92 & $148.60 \pm 6.39$ & $22.14 \pm 2.67$ & $150.24 \pm 6.33$ & 1$\sigma$ \\
19 & 10:07:39.26 & -60:06:38.9 & 15.14 & 0.81 & 1.07 & $150.41 \pm 12.78$ & $19.26 \pm 6.20$ & $151.64 \pm 12.70$ & 1$\sigma$ \\
20 & 10:07:19.04 & -60:27:46.3 & 14.43 & 0.99 & 0.98 & $139.80 \pm 7.90$ & $-61.54 \pm 24.79$ & $152.74 \pm 12.33$ & 1$\sigma$ \\
21 & 10:06:13.98 & -60:19:01.9 & 13.34 & 0.99 & 1.10 & $153.49 \pm 7.14$ & $24.52 \pm 1.34$ & $155.44 \pm 7.06$ & 1$\sigma$ \\
22 & 10:04:15.39 & -60:26:48.6 & 14.77 & 0.96 & 0.93 & $154.37 \pm 11.03$ & $28.57 \pm 3.95$ & $156.99 \pm 10.87$ & 1$\sigma$ \\
23 & 10:08:23.12 & -60:28:18.2 & 13.54 & 0.98 & 0.98 & $146.50 \pm 6.30$ & $57.66 \pm 1.27$ & $157.44 \pm 5.88$ & 1$\sigma$ \\
24 & 10:09:00.28 & -60:13:33.3 & 13.92 & 0.87 & 1.09 & $163.94 \pm 8.88$ & $-15.92 \pm 2.38$ & $164.71 \pm 8.85$ & 1$\sigma$ \\
25 & 10:04:39.86 & -60:12:08.0 & 14.22 & 0.92 & 1.12 & $163.61 \pm 10.88$ & $-19.73 \pm 8.68$ & $164.80 \pm 10.85$ & 1$\sigma$ \\
26 & 10:07:13.56 & -60:14:10.4 & 14.37 & 0.93 & 1.05 & $185.40 \pm 13.12$ & $21.03 \pm 2.87$ & $186.59 \pm 13.04$ & 1$\sigma$ \\
27 & 10:07:53.81 & -60:17:25.2 & 12.85 & 0.98 & 1.34 & $194.80 \pm 14.34$ & $12.40 \pm 0.89$ & $195.20 \pm 14.31$ & 1$\sigma$ \\
28 & 10:08:35.71 & -60:06:01.9 & 13.10 & 0.96 & 0.96 & $201.30 \pm 12.00$ & $2.18 \pm 0.86$ & $201.31 \pm 12.00$ & 1$\sigma$ \\
29 & 10:05:55.69 & -60:17:34.6 & 14.98 & 0.84 & 1.03 & $201.03 \pm 22.93$ & $-16.20 \pm 7.99$ & $201.68 \pm 22.86$ & 1$\sigma$ \\
30 & 10:08:05.78 & -60:21:12.2 & 14.88 & 0.93 & 0.95 & $198.03 \pm 18.30$ & $70.14 \pm 3.11$ & $210.09 \pm 17.28$ & 1$\sigma$ \\
31 & 10:06:16.22 & -60:28:47.1 & 14.26 & 0.96 & 1.00 & $204.38 \pm 15.62$ & $66.72 \pm 3.81$ & $214.99 \pm 14.89$ & 1$\sigma$ \\
32 & 10:08:30.59 & -60:09:44.6 & 13.51 & 0.76 & 1.04 & $64.93 \pm 1.41$ & $-19.93 \pm 3.08$ & $67.92 \pm 1.62$ & 2$\sigma$ \\
33 & 10:04:18.89 & -60:27:13.0 & 13.95 & 0.99 & 1.07 & $70.08 \pm 1.72$ & $24.47 \pm 3.70$ & $74.23 \pm 2.03$ & 2$\sigma$ \\
34 & 10:06:59.54 & -59:57:56.8 & 14.27 & 0.99 & 1.03 & $68.04 \pm 1.84$ & $30.96 \pm 8.32$ & $74.75 \pm 3.83$ & 2$\sigma$ \\
35 & 10:07:01.03 & -60:35:03.0 & 12.92 & 0.79 & 0.95 & $77.13 \pm 1.91$ & $20.10 \pm 0.50$ & $79.70 \pm 1.85$ & 2$\sigma$ \\
36 & 10:04:46.65 & -60:24:35.2 & 12.95 & 0.99 & 0.98 & $90.06 \pm 2.80$ & $-18.00 \pm 1.20$ & $91.84 \pm 2.75$ & 2$\sigma$ \\
37 & 10:07:29.56 & -60:24:55.2 & 14.67 & 0.99 & 0.97 & $89.91 \pm 3.49$ & $19.26 \pm 5.33$ & $91.95 \pm 3.59$ & 2$\sigma$ \\
38 & 10:05:53.18 & -60:27:38.7 & 14.47 & 0.87 & 1.05 & $93.30 \pm 3.30$ & $12.78 \pm 10.79$ & $94.17 \pm 3.59$ & 2$\sigma$ \\
39 & 10:06:00.02 & -60:08:12.2 & 11.57 & 0.99 & 0.90 & $93.36 \pm 2.82$ & $18.31 \pm 1.33$ & $95.14 \pm 2.78$ & 2$\sigma$ \\
40 & 10:06:32.10 & -60:17:02.6 & 13.16 & 0.95 & 0.93 & $96.74 \pm 2.35$ & $1.87 \pm 6.95$ & $96.76 \pm 2.35$ & 2$\sigma$ \\
41 & 10:05:11.92 & -60:08:47.3 & 15.11 & 0.95 & 1.02 & $207.84 \pm 24.62$ & $70.03 \pm 6.26$ & $219.32 \pm 23.42$ & 2$\sigma$ \\
42 & 10:05:47.64 & -60:25:15.7 & 14.93 & 0.82 & 1.01 & $225.63 \pm 24.63$ & $20.91 \pm 5.71$ & $226.59 \pm 24.53$ & 2$\sigma$ \\
43 & 10:06:40.26 & -60:28:36.0 & 14.82 & 0.99 & 0.97 & $228.61 \pm 23.26$ & $5.50 \pm 21.25$ & $228.67 \pm 23.26$ & 2$\sigma$ \\
44 & 10:08:39.95 & -60:28:00.7 & 13.33 & 0.96 & 0.98 & $240.29 \pm 17.86$ & $-8.83 \pm 1.35$ & $240.45 \pm 17.85$ & 2$\sigma$ \\
45 & 10:05:47.50 & -60:24:10.8 & 13.28 & 0.86 & 1.13 & $237.81 \pm 16.12$ & $63.44 \pm 0.43$ & $246.13 \pm 15.58$ & 2$\sigma$ \\
46 & 10:08:45.69 & -60:24:12.4 & 15.00 & 0.84 & 1.03 & $247.86 \pm 34.42$ & $18.48 \pm 6.68$ & $248.55 \pm 34.33$ & 2$\sigma$ \\
47 & 10:06:44.92 & -60:01:32.4 & 15.16 & 0.85 & 0.96 & $251.02 \pm 34.87$ & $13.15 \pm 5.26$ & $251.37 \pm 34.82$ & 2$\sigma$ \\
48 & 10:05:15.28 & -60:02:06.9 & 15.09 & 0.97 & 1.14 & $254.59 \pm 45.29$ & $57.93 \pm 4.10$ & $261.10 \pm 44.17$ & 2$\sigma$ \\
49 & 10:05:13.08 & -60:10:25.7 & 15.12 & 0.91 & 1.04 & $296.05 \pm 46.83$ & $9.64 \pm 6.51$ & $296.20 \pm 46.81$ & 3$\sigma$ \\
50 & 10:05:44.35 & -60:24:01.9 & 14.04 & 0.98 & 0.94 & $302.80 \pm 31.26$ & $35.93 \pm 1.58$ & $304.93 \pm 31.05$ & 3$\sigma$ \\
\hline
\end{tabular}
\end{table*}



\bibliography{references}{}
\bibliographystyle{aasjournalv7}



\end{document}